\ifdefined\XeTeXversion
 \DeclareFontFamily{TU}{ptm}{}
 \DeclareFontShape{TU}{ptm}{m}{n}{<->"[texgyretermes-regular.otf]:mapping=tex-text"}{}
 \DeclareFontShape{TU}{ptm}{m}{it}{<->"[texgyretermes-italic.otf]:mapping=tex-text"}{}
 \DeclareFontShape{TU}{ptm}{bx}{n}{<->"[texgyretermes-bold.otf]:mapping=tex-text"}{}
 \DeclareFontShape{TU}{ptm}{b}{n}{<->ssub*ptm/bx/n}{}
 \DeclareFontShape{TU}{ptm}{bx}{it}{<->"[texgyretermes-bolditalic.otf]:mapping=tex-text"}{}
 \DeclareFontShape{TU}{ptm}{b}{it}{<->ssub*ptm/bx/it}{}
 \DeclareFontShape{TU}{ptm}{m}{sc}{<->"[texgyretermes-regular.otf]:mapping=tex-text;+smcp"}{}
 \DeclareFontShape{TU}{ptm}{m}{sl}{<->ssub*ptm/m/it}{}
\fi
\documentclass[10pt,letterpaper,journal]{IEEEtran}
\usepackage{amsmath,graphicx,booktabs,cite,balance,xcolor,lmodern}
\normalfont
\usepackage[unicode,bookmarksnumbered,bookmarksopen,bookmarksopenlevel=1]{hyperref}
\newcommand{\PaperByline}{Shinan~Liu\textsuperscript{*}, Fangqing~Wan, Yuming~Zhang, and Qing~Ling\textsuperscript{*}%
  \thanks{All authors are affiliated with FANSAI INTELLIGENT TECH LIMITED, Hong~Kong,~China. The company provided R\&D funding as well as CPU and GPU computing resources.}%
  \thanks{\textsuperscript{*}\,\emph{Corresponding authors:} Shinan~Liu (\href{mailto:liushinan1998@hotmail.com}{\nolinkurl{liushinan1998@hotmail.com}}) and Qing~Ling (\href{mailto:harrison.ling@fscity.art}{\nolinkurl{harrison.ling@fscity.art}}).}}
\newcommand{\PDFByline}{Shinan Liu, Fangqing Wan, Yuming Zhang, Qing Ling}

\definecolor{ink}{HTML}{192F42}
\definecolor{teal}{HTML}{265387}
\hypersetup{pdftitle={Checkpoint Selection and Adaptation Dynamics in Singing Voice Conversion Banks},pdfauthor={\PDFByline},colorlinks=true,
    citecolor=teal,linkcolor=teal,urlcolor=teal,pdfdisplaydoctitle=true}
\graphicspath{{figures/}}

\newcommand{\appguide}{\hyperref[sup:start]{supplement}}
\newcommand{\appfig}[1]{Fig.~\ref{fig:#1}}
\newcommand{\apptab}[1]{Table~\ref{tab:#1}}
\newcommand{\appsec}[1]{Section~\ref{#1}}
\AtBeginDvi{}
\begin{document}
\title{Checkpoint Selection and Adaptation Dynamics in Singing Voice Conversion Banks}
\author{\PaperByline}
\markboth{PREPRINT, DECEMBER 2026}{CHECKPOINT SELECTION AND ADAPTATION DYNAMICS}
\IEEEaftertitletext{\vspace{-22pt}}
\maketitle
\raggedbottom
\begin{abstract}
For a bank of singing voice converters, choosing among checkpoints saved by epoch 200 improved predicted singing quality more than extending training to epoch 500 and keeping the final model. We evaluated 22 checkpoints for each of 138 singers, selecting on development recordings and testing on performances by other singers. Among the original 96 singers, the mean SingMOS-Pro gain over epoch 200 was 0.007 points for the final model, 0.057 for selection among the first ten checkpoints and 0.081 for selection among all 22. Full search also improved SingMOS-Pro for 36 of 42 additional singers. In the original group, requiring the selected checkpoint to preserve the epoch-200 similarity to the target on development recordings reduced mean gains in SingMOS-Pro and predicted PESQ. Yet the number of singers who improved on both quality measures and target similarity rose from 38 to 49. With a fixed budget of trial conversions, screening checkpoints and retesting the finalists improved mean SingMOS-Pro over uniform testing. We also tested whether a checkpoint selected for one singer could serve as a starting point for another. After adaptation on 30 seconds of target vocals, mean SingMOS-Pro was higher with the selected checkpoints than with the same donors' epoch-200 models. At 40 updates in a separate 16-singer experiment, both quality predictors favored 30 over 900 seconds of audio on average under all four starting policies.
\end{abstract}

\section{Introduction}
A bank of singing voice converters may store just one model per singer. Keeping the last checkpoint saves the cost of testing earlier ones, but the value of a long training run can depend on which of those checkpoints we keep.

\begin{figure}[!t]
\centering\includegraphics[width=\linewidth]{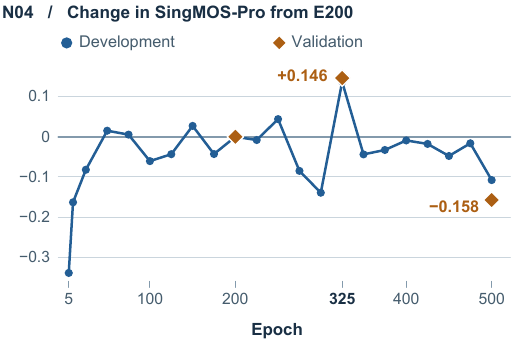}
\caption{Training run N04. The curve shows development scores. Diamonds mark validation scores at E200, the development choice E325 and the final checkpoint E500. Both series use their own E200 as the origin.}
\label{m:n04}
\end{figure}

For N04, judging the run by its final output would have led us to discard a useful model. The development recordings favored epoch 325. On separate validation performances it gained 0.146 SingMOS-Pro points over epoch 200, whereas the model at epoch 500 lost 0.158 (Fig.~\ref{m:n04}).

In a bank of models, results like N04's are easy to miss because singers who gain from longer training can offset those who lose. We asked whether trial conversions could identify which singers benefit from a later checkpoint. In a choice between epochs 200 and 500, development scores favored the later one for 54 of 96 singers. We held that number fixed and varied which singers received the late choices.

Selecting from 22 checkpoints can cost hundreds of conversions per singer. We compared ways to reduce that cost and tested whether the selected model also transfers to a new singer. We varied the donor's checkpoint and, in a separate study with fixed donors, the amount of target audio and the number of updates.

We selected checkpoints by predicted singing quality, with and without a minimum requirement on target similarity. A speech quality predictor provided a second assessment after selection. We used the same validation recordings for both predictors so that a change in their rankings could be traced to a particular singer and performance. All outcomes are machine scores (\appguide).

\section{Selection and evaluation}
\subsection{A checkpoint as a candidate model}
In singing voice conversion the source supplies the performance and the target supplies the voice. We call a trial conversion of one development recording with one candidate checkpoint a \emph{probe}. A full search over $K$ checkpoints and $J$ recordings costs $KJ$ probes per singer.

Early stopping uses validation error to decide when to end optimization \cite{prechelt1998}. We select from saved states after the run has finished. Maximizing a noisy estimate over many candidates can inflate the apparent gain \cite{cawley2010}, so we tested each choice on performances by singers absent from the development set.

The problem resembles allocating a fixed budget across training configurations \cite{bergman2024}. Successive elimination concentrates evaluations on promising candidates \cite{jamieson2016,li2018band}. For an already trained converter, an additional trial changes the melody, register and vocal delivery. A two-song screen may therefore discard a checkpoint before it encounters the material on which it performs best.

Existing singing converters adapt pretrained acoustic or synthesis networks to the target singer \cite{ning2023whisper,yamamoto2023t13}. To test whether a checkpoint transfers well, we fix the donor for each recipient and vary which of the donor's checkpoints supplies the initial weights. This separates performance on the donor's own voice from performance after adaptation.

\subsection{Native trajectories}
We analyzed a restricted archive of songs supplied to the project for research. The separation pipeline was configured for HT Demucs (\texttt{htdemucs\_ft}) \cite{demucs}. The original intakes of 32 and 64 singers yielded 48 singers in each of two recorded sex groups after linkage. Training used a median of 33.2 minutes per singer (range 21.1--47.9, including silence) from five to fifteen vocal stems. Each native run trained on the target's own 297--720 retained slices in batches of eight, starting from generic pretrained weights.

We trained pitch-conditioned 48-kHz Retrieval-based Voice Conversion (RVC) v2 models \cite{rvc} with a conditional flow and an adversarial waveform decoder \cite{kim2021vits,kong2020}. To continue from epoch 200 (E200) to epoch 500 (E500), we restored both networks, optimizers, learning-rate schedules, loss scaler and random state. This procedure includes a hardware change from A100 for the first 200 epochs to L4 for the extension.

We evaluated epochs 5 and 10 and every 25th epoch through 500. Each of 138 singers thus contributed one development trajectory with ten checkpoints through E200 and twelve later checkpoints. The last 42 singers formed a separate extension cohort. One further singer supplied only a donor model.

\begin{figure*}[!t]
\centering\includegraphics[width=\textwidth]{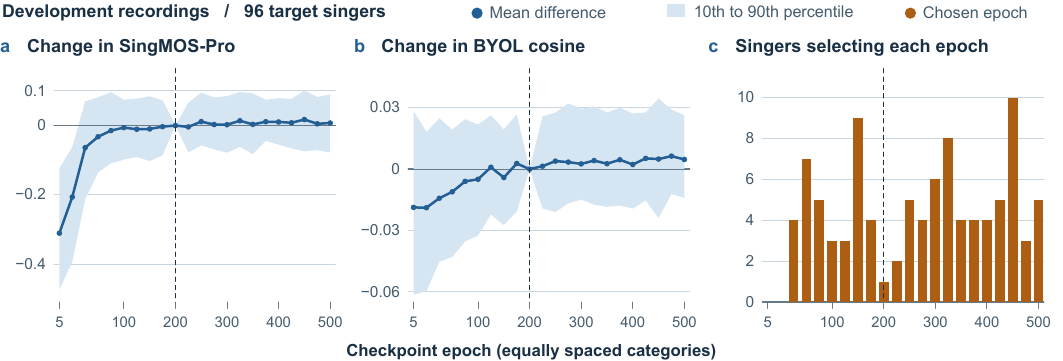}
\caption{Development scores at 22 checkpoints for the original 96 singers. We subtract each singer's own E200 score on the same recording before averaging. The band shows variation among singers. The dashed line marks E200. The bar heights in (c) count the epochs chosen by mean singing quality.}
\label{m:curve}
\end{figure*}

\subsection{Recordings and measurement}
The development set comprised 20 recordings from 13 performers and the validation set 30 recordings from 17 others. The clips last 20--40 seconds and include Mandarin, Cantonese, English, Japanese and Korean singing (Table~\ref{tab:split-audit}). We split by performer using normalized source artist metadata, so different recordings of one composition can occur on both sides.

Removing each target's own performances excluded four target--recording pairs at all 22 epochs from the original bank's 42,240 development cells, leaving 42,152 scores. Four exclusions on validation left 2,876 eligible pairs per rule. Within each pair we held the input, transposition, feature retrieval, inference seed and reference fixed. Direct conversion used zero pitch shift, a disabled feature index and a 44.1-kHz output path.

Listening studies measure identity and naturalness separately \cite{huang2023svcc,violeta2025}. We retained three automatic outcomes. The development rule maximizes the overall SingMOS-Pro prediction of singing quality $Q$ \cite{tang2026singmospro}. The model receives unpadded ten-second segments at 16 kHz with domain setting 1. The second quality predictor, SQUIM Objective \cite{kumar2023squim,torchaudiosquim}, estimates wideband PESQ directly from the output. We denote this estimate by $P$. The predictor was trained on speech enhancement data \cite{reddy2020dns} and normalizes input amplitude internally \cite{squimforward}. We resampled to 16 kHz and used four-second windows, retaining segments of at least one second with root mean square amplitude of at least 0.001. A score required two eligible segments and coverage of at least half the recording. Both predictors weight windows by duration.

We measure similarity $S$ by the cosine between the converted vocal and the target in a singer representation learned with Bootstrap Your Own Latent (BYOL) \cite{torres}. Each singer kept one reference across checkpoints, a 10-, 15- or 20-second excerpt or, for 16 singers, an archived centroid. When $S$ constrains selection, validation tests the same encoder on new performances. The duration study adds a separate ECAPA verification encoder \cite{ecapa}.

\subsection{Paired estimates}
Let $J_t$ contain the eligible validation recordings for singer $t$. Write $y_{tj}(p)$ for a score obtained on recording $j$ under selection rule $p$. We compare rules $p$ and $b$ using
\begin{align}
 d_t(p,b)&=\frac{1}{|J_t|}\sum_{j\in J_t}
 \{y_{tj}(p)-y_{tj}(b)\},\\
 \Delta(p,b)&=\frac{1}{n}\sum_{t=1}^{n}d_t(p,b).
\end{align}
This gives each singer equal weight. When two rules choose the same checkpoint we score the output once and retain the paired zero. We count a joint gain only if all required differences are positive before rounding, distinguishing gains on an individual performance from gains on a singer's mean.

Intervals for the completed two-predictor panel use 12,000 crossed bootstrap draws. We resample recipients within each recorded group and independently resample source performers, retaining each performer's recordings together. Within each draw the same weights apply to all rules. Earlier grid analyses retain their 20,000-draw intervals. Further diagnostic intervals are descriptive and condition on the selected checkpoints. We specify the smaller studies' sampling units separately.

\section{Choosing an epoch for each singer}
\subsection{Direct conversion on held-out performers}
After about 100 epochs the mean development curve varies little relative to the spread among singers (Fig.~\ref{m:curve}). We chose each singer's checkpoint by mean development $Q$ on eligible performances, breaking ties by higher $S$, then earlier epoch. This rule (Full) chose an epoch before 200 for 35 singers, E200 for one and a later epoch for 60. Even the most frequent choice, E450, served only ten singers.

We compared Full with E200 and E500 on 30 validation recordings, fixing the choices before completing the secondary quality scoring. Of 8,640 assignments, 8,460 were distinct conversions before excluding self-performances, since five singers selected E500 and one selected E200.

\begin{table*}[!t]
\centering\small
\caption{Native checkpoint policies on 96 singers. Changes are relative to E200. The last three columns count singers with strict gains on the indicated measures. Each rule uses the same 2,876 eligible singer--recording pairs.}
\label{m:retention}
\setlength{\tabcolsep}{5.3pt}
\begin{tabular}{@{}lrrrrrrrr@{}}\toprule
Policy & $Q$ & $S$ & $\Delta Q$ & $\Delta P$ & $\Delta S$ & $Q,P$ up & $Q,S$ up & All three up\\\midrule
Fixed E200 & 3.5963 & .6680 & 0 & 0 & 0 & --- & --- & ---\\
Fixed E500 & 3.6037 & .6755 & $+.0074$ & $+.0143$ & $+.0075$ & 29 & 32 & 21\\
Shared E450 & 3.6103 & .6746 & $+.0139$ & $+.0191$ & $+.0066$ & 37 & 38 & 29\\
Choose through E200 & 3.6536 & .6682 & $+.0573$ & $+.0446$ & $+.0002$ & 47 & 32 & 23\\
Choose through E500 (Full) & 3.6774 & .6751 & $+.0810$ & $+.0549$ & $+.0071$ & 64 & 49 & 38\\
Full with similarity floor & 3.6608 & .6855 & $+.0644$ & $+.0422$ & $+.0175$ & 51 & 71 & 49\\\bottomrule
\end{tabular}
\end{table*}

\begin{figure*}[t]
\centering\includegraphics[width=\textwidth]{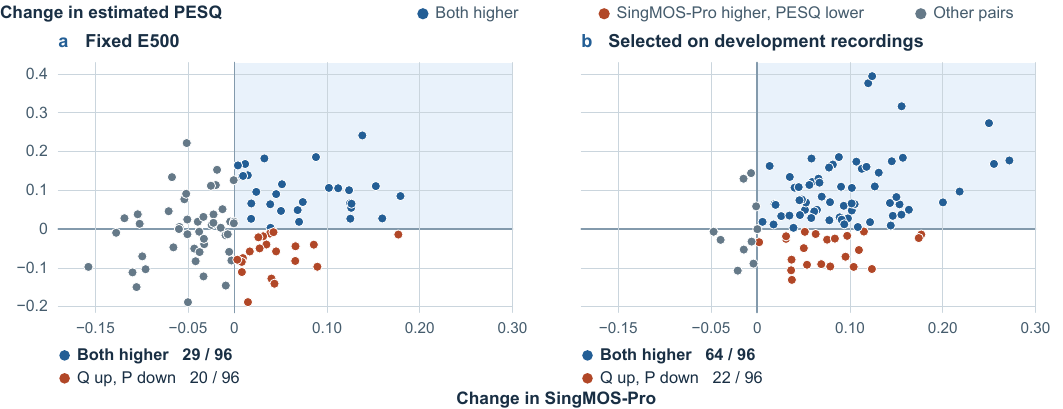}
\caption{Changes from E200 on validation, with each point representing one singer. In (a) all models continue to E500. In (b) the development recordings determine the retained epoch. For the one singer who retained E200, both changes are zero.}
\label{m:scatter}
\end{figure*}

Keeping E500 raised $Q$ for 49 singers and lowered it for 47. Relative to E200, mean $Q$ changed by $+0.0074$ $[-0.0093,0.0247]$ and $P$ by $+0.0143$ $[-0.0069,0.0358]$. Selecting from the same training runs, Full gained 0.0810 $[0.0662,0.0969]$ in $Q$, 0.0549 $[0.0342,0.0787]$ in $P$ and 0.0071 $[0.0023,0.0123]$ in $S$. Full outscored E500 on $Q$ for 83 singers and chose E500 itself for five.

The gains were more consistent across singers than across individual performances. Compared with E200, Full improved both quality predictions for 64 singers, $Q$ alone for 22 and $P$ alone for three (Table~\ref{m:retention}, Fig.~\ref{m:scatter}). Six lost on both and one retained E200. Both quality predictions rose on 1,316 of 2,876 pairs (45.8\%). Requiring higher $S$ as well left 38 singers and 774 pairs (26.9\%).

\subsection{Selection bias under partial scoring}
The first ten singers with E500 speech scores had been selected for late checkpoints in an earlier study. Their E500 gains over E200 averaged 0.0759 in $Q$ and 0.0533 in $P$, compared with $-0.0006$ and 0.0098 for the other 86 (\apptab{pcoverage}). We evaluated all 96 with choices fixed (\appsec{b-complete}, \appsec{b-p-by-target}).

\subsection{The value of intermediate states}
How much of the gain was already available at E200? Selecting among the first ten checkpoints raised $Q$ by 0.0573 $[0.0413,0.0739]$ over keeping E200, with changes of $+0.0446$ in $P$ $[0.0221,0.0696]$ and $+0.0002$ in $S$ $[-0.0040,0.0045]$. Extending the search through E500 added 0.0238 in $Q$, 0.0104 in $P$ $[-0.0054,0.0262]$ and 0.0070 in $S$. For both $Q$ and $S$ the median change was zero. Of the 60 singers who switched, 28 gained on both and four lost on both. The other 36 retained the earlier choice.

One might instead choose a single epoch for the whole bank using the same development performances. That rule favored E450. On validation, individual selection still gained 0.0671 in $Q$ $[0.0514,0.0834]$ and 0.0359 in $P$ $[0.0159,0.0576]$ over E450, with a difference of $+0.0005$ $[-0.0042,0.0052]$ in $S$.

\subsection{A control that preserves the number of late choices}
A singer-specific rule can gain simply by retaining later checkpoints more often. To test whether it also sends the late choices to the right singers, we restricted selection to E200 and E500, the two epochs with complete validation coverage.

The development rule picked E500 for 29 of 48 female and 25 of 48 male targets. We redistributed the decisions within each group on every recording, restricting the recipient set to eligible singers. Each singer retained their own weights at the assigned epoch. With $p_{bj}$ the observed fraction assigned E500 in group $b$ on recording $j$, the mean over all reallocations for target $t$ in that group is
\begin{equation}
 \bar y_{tj}=(1-p_{bj})y_{tj}(200)+p_{bj}y_{tj}(500).
\end{equation}
The expectation allows a singer to retain the original decision. It fixes the number of late choices within each group and performance.

\begin{figure}[!t]
\centering\includegraphics[width=\linewidth]{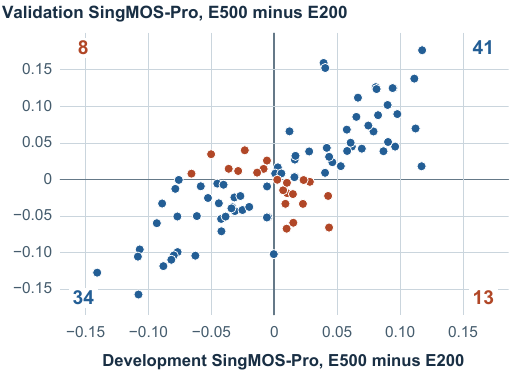}
\caption{The decision between E200 and E500. A point to the right of zero selects E500 on development recordings. A point above zero favors E500 on validation recordings. The two signs agree for 75 singers. Numbers count singers in each quadrant.}
\label{m:binary}
\end{figure}

The development choice favored the higher validation $Q$ for 75 singers, the higher $P$ for 59 and the higher $S$ for 46 (Fig.~\ref{m:binary}). Accounting for the size of each difference, personalization gained 0.0215 in $Q$, 0.0111 in $P$ and 0.0010 in $S$ over reallocation (Table~\ref{m:assign}). We know this expectation exactly because both checkpoints covered all eligible validation inputs.

\begin{table}[!t]
\centering\small
\caption{Personalized choice between E200 and E500 minus reallocation of the same epoch counts. Intervals use 16,000 crossed resamples with fixed choices and proportions.}
\label{m:assign}
\setlength{\tabcolsep}{4.4pt}
\begin{tabular}{@{}lrrr@{}}\toprule
Outcome & Gain & 95\% interval & Correct\\\midrule
SingMOS-Pro & $+.0215$ & $[+.0153,+.0281]$ & 75/96\\
Estimated PESQ & $+.0111$ & $[+.0016,+.0206]$ & 59/96\\
BYOL cosine & $+.0010$ & $[-.0016,+.0038]$ & 46/96\\\bottomrule
\end{tabular}
\end{table}

Could we make that decision from the training set alone? The 39--90 batch attempts per epoch correlated with gross minutes of vocals ($r=0.92$). We fitted linear models of the development change from minutes or batch count, leaving one singer out at a time. The duration rule chose E500 for all 96 singers and the batch rule for 93. They predicted the better validation score for 49 and 48 singers, respectively, compared with 75 for trial conversions (Fig.~\ref{m:binary}).

The development set had complete coverage of all 22 checkpoints. Holding out one source performer at a time, we chose on the others and redistributed epoch labels in the held-out fold. The gain from giving each singer their own choice rose from 0.0209 in $Q$ for two epochs to 0.0685 for the ten through E200 and 0.0766 for all 22.

\subsection{Selecting for identity as well as quality}
Maximizing the singing score can select a checkpoint whose output resembles the target less closely. We therefore required each candidate to match or exceed E200's mean development $S$ before maximizing $Q$. This floor changed 45 choices. On validation, the number of singers who gained on both $Q$ and $S$ rose from 49 under Full to 71, and the corresponding count of performances rose from 1,148 to 1,391. Fourteen singers retained E200 and three lost similarity.

The trade-off depends on which outcomes must improve together. The floor raised the count above E200 on all three measures from 38 to 49 singers but reduced the count gaining on both quality predictors from 64 to 51. Thirty-six met the three-measure criterion under both rules, 13 only with the floor and two only without it. Relative to Full the floor changed mean $Q$ by $-0.0166$, $P$ by $-0.0128$ $[-0.0270,0.0011]$ and $S$ by $+0.0104$.

After excluding nine recordings with prior uses, Full still gained 0.0828 in $Q$ and 0.0556 in $P$ over E200 on the remaining 2,012 pairs (\apptab{b-history}). With the floor, the number gaining on both $Q$ and $S$ rose from 52 to 70. The count for all three measures rose from 38 to 48.

\subsection{Additional singers}
We repeated the 22-checkpoint grid for 42 additional singers from five intakes, using the same recordings. Some diagnostics were available for the first 39 before the six-policy comparison. The final three joined later.

The advantage of individual selection carried over to the additional singers (1,240 eligible validation pairs). Relative to E200, Full gained 0.0729 in $Q$ $[0.0543,0.0933]$, whereas retaining E500 changed $Q$ by $-0.0193$ $[-0.0411,0.0025]$. Under Full, 36 singers improved, two lost and four kept E200. Mean $S$ changed by $+0.0005$ $[-0.0058,0.0074]$. We resampled targets within intake and source performers independently, holding decisions fixed (\apptab{b-42}). Of all 138 choices, 78 fell after E200 and only six at E500.
\begin{figure*}[!t]
\centering\includegraphics[width=\textwidth]{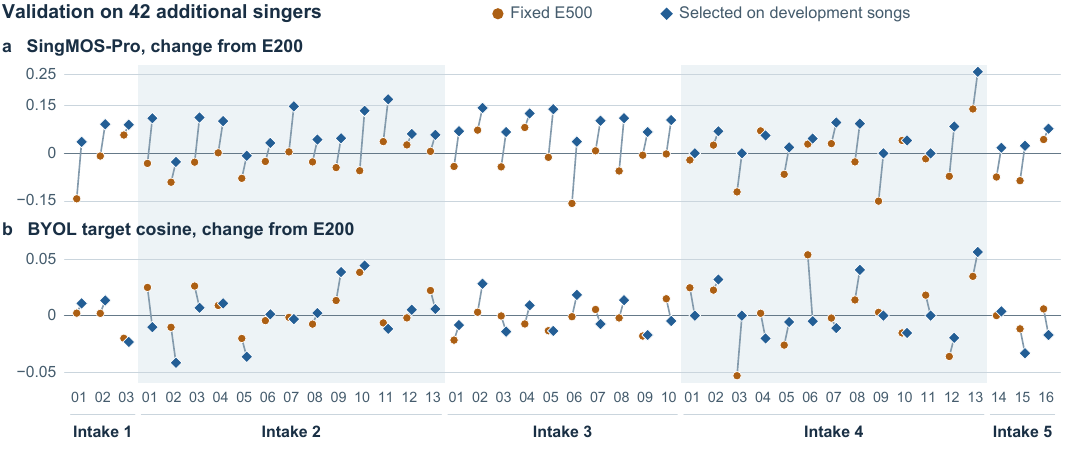}
\caption{Results for 42 additional singers on the validation recordings. Each line pairs the final checkpoint (circle) with the checkpoint selected on development recordings (diamond) for one singer. Both use that singer's E200 as baseline. The five intakes contain 3, 13, 10, 13 and 3 singers. Section~\ref{app:addsingers} maps the numbers to the full codes.}
\label{m:other42}
\end{figure*}

Full beat E500 on $Q$ for 40 of 42 singers, with one tie (Fig.~\ref{m:other42}). Yet for singers 02 and 05 in Intake 2 it only reduced the loss relative to E200. Across the extension, 18 of 42 gained on both $Q$ and $S$ over E200.

\section{Allocating trial conversions}
\label{m:budget}
\subsection{The first few recordings}
A full search over 22 checkpoints and 20 recordings can cost 440 conversions per singer. To estimate how quickly the benefit of additional songs falls off, we replayed smaller budgets within development, holding out one performer at a time and testing each choice on that performer's recordings.

We enumerated the single-recording choices and drew 512 subsets for each of 3, 5, 8 and 12 probes per checkpoint, using the same random order across rules. One recording gained 0.0267 in $Q$ over E200 and five gained 0.0570. Averaging over subsets, 94 of 96 singers benefited from this increase. The next seven recordings cost 154 more conversions for a further gain of 0.0140. With five probes, adding the similarity floor cost 0.0095 in $Q$ and gained 0.0087 in $S$ (\appfig{probe}).

\subsection{Three ways to use 110 conversions}
At 110 conversions per singer we could test the ten checkpoints through E200 on eleven recordings each (C) or all 22 on five (W). A third schedule (T) tests all 22 on just two recordings, then spends the remaining conversions on six finalists (Table~\ref{m:cost}). Each finalist keeps its opening scores and receives eleven more, for a mean over 13 distinct recordings.

\begin{table}[!t]
\centering\small
\caption{Schedules with 110 development conversions per target. Duration counts each use of a performance.}
\label{m:cost}
\setlength{\tabcolsep}{4pt}
\begin{tabular}{@{}lrrr@{}}\toprule
Schedule & First stage & Additional & Seconds\\\midrule
Capped (C) & $10\times11$ & 0 & 3,900--4,000\\
Wide (W) & $22\times5$ & 0 & 3,520\\
Two stages (T) & $22\times2$ & $6\times11$ & 3,820--3,880\\\bottomrule
\end{tabular}
\end{table}

Under T the six highest opening scores qualify. With the similarity constraint, T retains E200 and the best five others, then applies the floor on all 13 recordings. C and W apply it on their own probe sets. \appsec{app:fixed-choices} identifies the file of individual decisions and scores.

Each set of 13 recordings permits 78 possible opening pairs. We tried all of them, averaging first over pairs and then over sets so that every two-stage schedule received equal weight.

In development T gained 0.0107 in $Q$ over W, with a positive mean across probe sets for 86 of 96 singers. A single independent draw of each schedule gave a less decisive comparison. Averaging within recipients first, T won 32.7\% of held-out comparisons, tied 40.5\% and lost 26.7\%.

\subsection{A fixed order for new performances}
For validation we fixed one order of the development recordings. After excluding the recipient's own recordings, we favored a new language in the first five slots, then an unused performer and the least represented language, with ties resolved by a hash of the recording identifier. Each rule used a prefix. The first five recordings were Q43, Q09, Q12, Q25 and Q45. \apptab{b-order} gives every 13-recording sequence.

Earlier probe curves informed the schedules, and prior studies had used the validation panel. We fixed all six choices per singer from development data before generating any missing conversions. Shared checkpoints reused the same output, leaving 2,876 eligible pairs per rule.

\begin{figure*}[!t]
\centering\includegraphics[width=\textwidth]{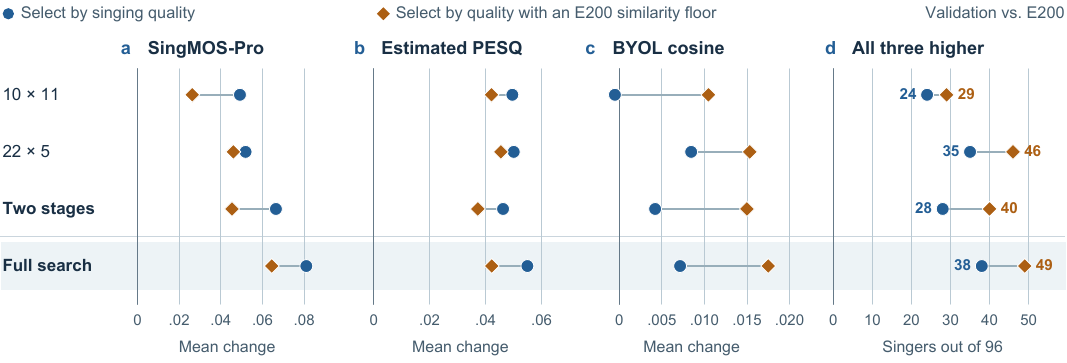}
\caption{Fixed probe schedules on separate validation recordings. The first three rows use 110 conversions per singer. Full search uses up to 440. Circles maximize the singing score and diamonds add a development similarity floor at E200. Panel (d) counts singers above E200 on all three validation measures.}
\label{m:probes}
\end{figure*}

All six 110-probe schedules improved on E200 in both mean quality predictions (Fig.~\ref{m:probes}). The two-stage gains were 0.0664 $[0.0506,0.0828]$ in $Q$ and 0.0462 $[0.0244,0.0695]$ in $P$. The change in similarity was $+0.0042$ $[-0.0005,0.0092]$. Both quality means rose on each of the 30 inputs. Among singers, 52 gained on both, 24 on $Q$ alone and ten on $P$ alone. Six lost on both and four retained E200.

At the same trial budget, two-stage screening (T) gained 0.0146 $[0.0038,0.0261]$ in $Q$ over uniform testing (W), or 0.0164 $[0.0050,0.0286]$ after we excluded nine previously used recordings. The full-panel changes were $-0.0042$ $[-0.0079,-0.0008]$ in $S$ and $-0.0038$ $[-0.0189,0.0106]$ in $P$. The schedules agreed for 46 singers. Of the other 50, both predictors favored T for 17 and W for nine, with opposite rankings for 24.

Relative to T, full search gained 0.0146 $[0.0071,0.0232]$ in $Q$, 0.0087 $[-0.0018,0.0202]$ in $P$ and 0.0029 in $S$ across all 96 singers. Full and T chose the same epoch for 60 singers. Among the other 36, both predictors favored Full for 20 and T for three, with opposite rankings for 13.

\subsection{The similarity constraint under a fixed budget}
Once we required the similarity floor, T and W differed by only $-0.0006$ in mean $Q$ (T minus W). The number improving on all three outcomes rose from 35 to 46 for W and from 28 to 40 for T. Requiring gains only on $Q$ and $S$ gave 62 for constrained W and 58 for constrained T. Under the floor, 36 singers improved on all three measures with both W and Full, ten with W alone and 13 with Full alone (\appfig{guard-change}).

Although only $Q$ entered the development ranking of quality, we could compare the top choices of $Q$ and $P$ after selection. Across 343 singer--epoch combinations from E200 and the six schedules, they agreed on the best epoch for 45 of 96 singers and 1,047 of 2,876 individual conversions. Adding Full and E500 expanded the set to 451 combinations and reduced agreement to 36 singers and 835 conversions. With all 12 policies the predictors agreed for 32 singers (\appsec{b-complete}).

\subsection{Sensitivity to the opening pair}
Keeping the 13 final recordings and total audio duration fixed, we varied the two recordings that screened the checkpoints. Four of the ten pairs among the first five met the original duration constraint. We compared Q43 and Q09 with the other three eligible pairs.

\begin{figure}[!t]
\centering\includegraphics[width=\linewidth]{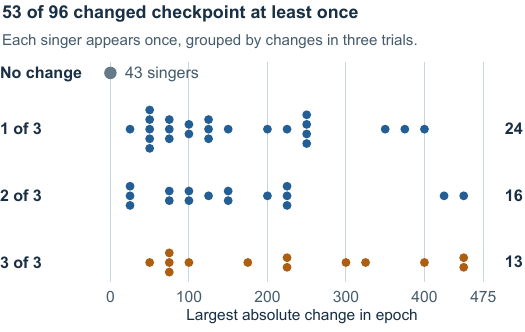}
\caption{The final 13 recordings and the number of audio seconds are fixed. For each singer who changed at least once, a dot gives the largest absolute shift from the epoch selected by the original screening pair. The counts at right refer to disjoint groups.}
\label{m:opening}
\end{figure}

Changing only the opening pair affected the choice for 53 singers at least once. The three substitutions changed 28, 32 and 35 decisions, with 13 singers switching in every trial and 35 moving by at least 100 epochs in one or more trials (Fig.~\ref{m:opening}). Of the 95 changes, only 71 led to an alternative fully scored by another policy. Since coverage depends on which epochs those policies chose, we use these substitutions to assess decision stability (\apptab{b-alts}).

\subsection{Matching the duration of the probes}
T and W used equal numbers of conversions but processed different amounts of audio in validation. To match duration as well, we replayed both schedules within development, holding out one source performer at a time. Both tested all 22 checkpoints on the same opening pair. T then tested six finalists on eleven recordings totaling 330 seconds and W tested all 22 on three of those recordings totaling 90 seconds. Each second stage used 1,980 seconds of audio.

Exact matches existed in 1,049 of 1,244 target--performer folds, covering all 96 targets and 1,334 pairs from 11 of 13 performers. Within a fold, we evaluated each choice on the omitted performer's recordings and averaged over feasible opening pairs and eleven-recording sets. Eligible triples received equal weight within each set.

The advantage of T on $Q$ persisted at equal duration, with a gain of 0.0094 $[0.0066,0.0126]$ (Fig.~\ref{fig:b-replay}). The similarity difference changed sign to $+0.0017$ $[0.0008,0.0027]$. This post hoc replay also changed the performances and averaged over orders, so we cannot attribute the reversal to duration alone.

\section{Using a retained checkpoint for another singer}
\subsection{Separating donor identity from epoch}
We held the donor fixed for each of 96 recipients and took its generator and discriminator at E200, E500 or the donor's own development choice. Each block of 20 singers supplied four participants from an earlier pairing experiment and two others selected by hash order. After self-exclusion we chose among five or six donors by BYOL cosine using three ten-second recipient excerpts and three one-minute excerpts per donor.

Each run used the same 30 seconds of recipient vocals for 20 epochs, with two seeds and batch size eight. We reset the AdamW optimizers \cite{loshchilov2019adamw} and trained in single precision with $\beta=(0.8,0.99)$ and $\epsilon=10^{-9}$. After $u$ successful generator and discriminator update pairs the rate for the next step was $10^{-4}(0.999875)^{u/B}$, with $B$ equal to the batches in a recipient epoch. The runs took 40--100 update pairs, with a median of 60. We used seeds 831101 and 831102. We converted the validation inputs at zero pitch shift with feature retrieval disabled.

Excluding performances by either party left 2,853 eligible pairs. We compared checkpoints on the same performances within each role, scoring identity against the donor for direct conversion and against the recipient after adaptation.

\subsection{Weighting recipients and donors}
A checkpoint chosen solely on the donor's own conversions improved $Q$ after transfer for 65 of 96 recipients, 40 of whom also gained in $S$. Compared with starting at E200, the mean gain was 0.0318 $[0.0123,0.0522]$ in $Q$, with a change of $+0.0046$ $[-0.0005,0.0098]$ in $S$. Starting at E500 gave a smaller gain of 0.0149 in $Q$ (Table~\ref{m:transfer}).

\begin{table}[!t]
\centering\small
\caption{Change after adapting a different checkpoint from the same donor. Recipient means give each recipient one vote. Donor means first average recipients within a donor.}
\label{m:transfer}
\setlength{\tabcolsep}{3.6pt}
\begin{tabular}{@{}llrrr@{}}\toprule
Unit & Start vs.\ E200 & $\Delta Q$ & $\Delta S$ & $Q$ up\\\midrule
Recipient & E500 & $+.0149$ & $+.0008$ & 55/96\\
 & Selected & $+.0318$ & $+.0046$ & 65/96\\
Donor & E500 & $+.0129$ & $-.0009$ & 8/12\\
 & Selected & $+.0298$ & $+.0057$ & 9/12\\\bottomrule
\end{tabular}
\end{table}

\begin{figure*}[!t]
\centering\includegraphics[width=\textwidth]{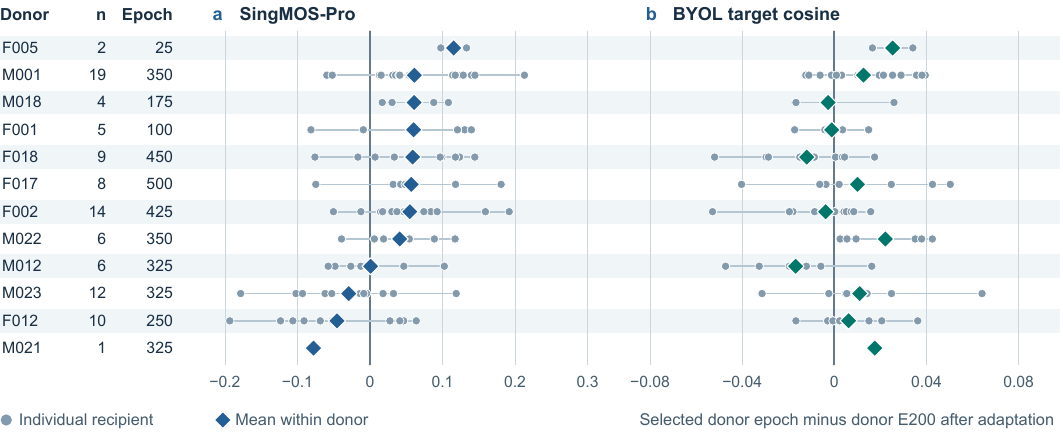}
\caption{Each dot shows one recipient after 20 epochs on 30 seconds of singing. A diamond marks the mean among the $n$ recipients who used the same donor. The epoch column gives the donor's development choice. Rows follow the mean change in the singing score. All comparisons use the same donor at E200 as the baseline.}
\label{m:effects}
\end{figure*}

The 96 recipients drew on twelve donors. M001 supplied 19 starts and M021 only one (Fig.~\ref{m:effects}). Choosing M001's E350 raised $Q$ by 0.0611 on average for its recipients. Weighting all twelve donors equally gave a mean gain of 0.0298 with a wider donor-by-source interval $[-0.0037,0.0625]$. Of the ten donors that improved in direct use, eight improved on average for their recipients (\appfig{reuse}). We then set M001 aside. Among the eleven remaining donors serving 77 recipients, omitting one donor at a time gave donor-weighted gains from 0.0181 to 0.0374.
\section{Duration and update count}
\label{m:duration}
\subsection{Following the same target through training}
The donor comparison gave every starting model 20 epochs on the same 30 seconds. With more singing, a fixed epoch budget also permits more updates. We separated these changes in a study of 16 of the 96 recipients. Each block of eight used a single E200 donor, F012 or M001, so the starting weights stayed fixed as we varied duration within each singer.

We divided separated stems into 2.5-second windows, screened them for signal level, clipping and voicing, and varied the order of windows across three repeats. The sampler cycled through works and stratified excerpts by median pitch. Within each repeat, every shorter set was a prefix of the longer ones. The eight sets contained 30, 60, 120, 180, 300, 450, 600 and 900 seconds. Three seeds (831101, 831102 and 831103) jointly varied excerpt order and optimization. Each duration began from the same weights. We saved epochs 1, 3, 5, 10, 15 and 20, giving 384 trajectories and 2,304 checkpoint instances.

Converting the same two 40-second English performances by outside singers yielded 4,608 mono outputs at 48 kHz. We used RMVPE \cite{wei}, zero transposition and no feature index. Each 20-second reference came from a work excluded from adaptation and self-conversion. For 14 singers the reference work was available during native training, so we compare support durations only between short runs. Section~\ref{app:dosemethods} gives sampling and reference details.

As in the donor-epoch test, we counted successful update pairs. To keep the learning rate at a given update independent of support duration, we used $u/B_{180}$ in the exponent, where $B_{180}$ is the number of batches in a 180-second epoch for that target and repeat.

\begin{figure*}[!t]
\centering\includegraphics[width=\textwidth]{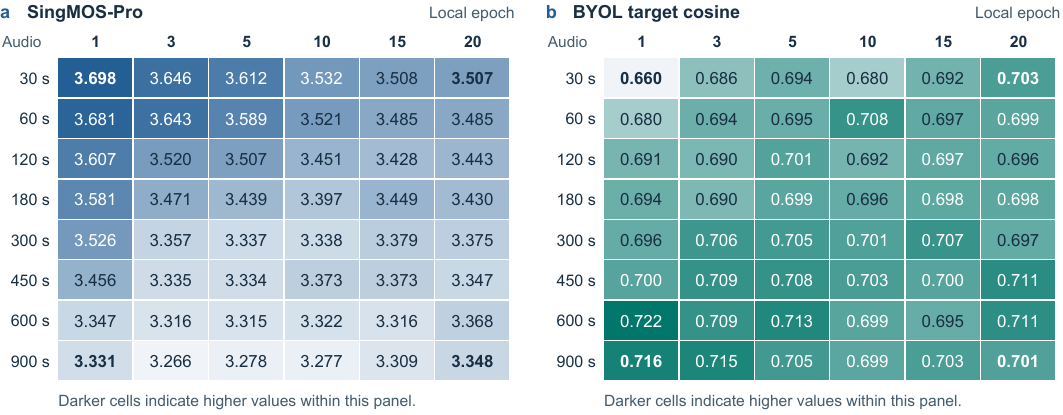}
\caption{Adaptation with fixed donors. Each cell averages six observations per recipient (two inputs and three repeats) and then weights the 16 recipients equally. Reading across a row follows a run. Reading down a column increases both available audio and the typical number of updates. Before adaptation (epoch zero), the two fixed donors averaged 3.724 on SingMOS-Pro and 0.606 on BYOL cosine against the target references.}
\label{m:heat}
\end{figure*}

For each target we formed paired differences within repeat and performance before averaging the six observations. We used 20,000 target bootstrap draws for pointwise intervals \cite{efron1979}, conditional on the two inputs and the original donors. A separate sign analysis tested the extreme durations at each of six epochs and the first and last epochs at eight durations. For the two outcomes together this gives 28 tests, with Holm adjustment across the family \cite{holm1979}. We distinguish these endpoint tests from intermediate comparisons chosen after inspecting the grid.

\subsection{Comparisons at a fixed epoch}
With 30 seconds of singing, the first few updates changed target similarity while leaving the singing score close to the donor's (Fig.~\ref{m:heat}). Before training, the donors averaged 3.7240 in $Q$ and 0.6060 in $S$ against the recipients' references. The first epoch took two to four update pairs and gave means of 3.6978 and 0.6604. At epoch 20 these means were 3.5074 and 0.7028. All 16 singers lost singing score from epoch one to twenty and 14 gained similarity (Holm-adjusted sign probabilities 0.00085 and 0.0711, respectively). ECAPA similarity rose by 0.0841 for the 15 singers with complete scores.

With 900 seconds, the first epoch alone took a median of 47 updates. Measured from the lowest observed mean $Q$ (3.2656 at epoch three), the recovery by epoch twenty amounted to 0.0823 $[0.0420,0.1210]$, with gains for 14 singers. We identified that low point after inspecting the curve. Using the planned comparison with epoch one instead gives a much smaller gain of 0.0166 $[-0.0523,0.0734]$.

By epoch 20 the median update counts were 940 for 900 seconds and 40 for 30 seconds (Section~\ref{b-means} gives means, between-recipient standard deviations and update counts). The longer condition lost 0.1595 in $Q$ $[-0.2315,-0.0970]$ and 0.0016 in $S$ $[-0.0263,0.0243]$. All 16 recipient means fell in $Q$, although only twelve fell on the first input and fourteen on the second. The small mean change in similarity combined eight gains with eight losses (Section~\ref{app:gridtargets}).

\subsection{Comparisons at a fixed update count}
Matching the saved epochs by update count would have restricted the comparison to short excerpts. At 60 updates, for instance, 35 of 36 eligible target--repeat pairs compared 60 seconds with 120. None reached 900 seconds.

We therefore obtained checkpoints at exactly 10, 25 and 40 updates for both 30 and 900 seconds, holding donor, seed, learning-rate schedule and query fixed within a pair. The 16 singers and three repeats gave 288 states and 576 external conversions, including 180 scores we could reuse where the state coincided with a saved epoch.

\begin{table}[!t]
\centering\small
\caption{900 seconds versus 30 at the same update count. Each mean uses 16 recipients, both English performances and all three seeds.}
\label{m:updates}
\setlength{\tabcolsep}{3.4pt}
\begin{tabular}{@{}rrrrr@{}}\toprule
Updates & $Q$, 30 s & $Q$, 900 s & $\Delta Q$ & $\Delta S$\\\midrule
10 & 3.6127 & 3.5481 & $-.0646$ & $+.0023$\\
25 & 3.5354 & 3.4253 & $-.1101$ & $+.0122$\\
40 & 3.5113 & 3.3187 & $-.1927$ & $+.0178$\\\bottomrule
\end{tabular}
\end{table}

The longer condition still lost 0.1927 points in $Q$ at 40 updates (95\% interval for the loss $[0.1403,0.2566]$, Table~\ref{m:updates}). All 16 recipient means and 75 of 96 input--seed differences favored 30 seconds. At this point the optimizer had made 10--20 passes over the short set but had yet to finish a single pass over the longer one, which took 46--48 batches. The same update budget thus allowed very different amounts of repetition.

Even at 30 seconds, epoch 20 and update 40 need not coincide for an individual singer. The means of $Q$ at these two points were 3.5074 and 3.5113, respectively.

\subsection{Early learning-rate schedule}
A fresh AdamW optimizer can make a large first update \cite{kingma2015adam,loshchilov2019adamw}. To test whether the early drop in $Q$ persisted under a gentler start, we added learning-rate warmup \cite{kalra2024warmup} at 900 seconds.

For the first seed we multiplied both learning rates at update $u$ by $\min(u/100,1)$, counting from one. At epoch one, warmup gained 0.3053 in $Q$ and lost 0.0254 in $S$. By the prespecified third epoch the ramp had ended and the $Q$ difference was just 0.0039 $[-0.0856,0.0956]$. At epoch 20 it was $-0.0351$ $[-0.1102,0.0400]$ (Section~\ref{b-warmup}).

\section{Sensitivity to the starting voice}
\subsection{Exchanging the two original donors}
At 40 updates, the mean similarity gain of 0.0178 for longer support masked opposite results in the two groups. All eight recipients of F012 lost similarity (mean $-0.0238$), while all eight recipients of M001 gained (mean $+0.0595$). The donors also differed in their initial cosine to the respective target references, 0.7640 and 0.4479.

We could not tell from these two groups whether the opposite signs followed the starting voices or the recipients. Exchanging the donors gave us a comparison within each group. Among the original recipients of F012, switching to M001 reversed the mean change in similarity from $-0.0238$ to $+0.0413$. In the other group, switching from M001 to F012 reduced the gain from $+0.0595$ to $+0.0104$. The singing score was more consistent. All 16 means still favored 30 seconds.

We added two further starting conditions. One changed the singer within the original block, replacing F012 and M001 with F018 and M012. The other retained the original singers and transferred their development-selected checkpoints, E250 and E350. Each of the three additional conditions used the original segments and query pair. In all, 288 additional runs supplied 864 states and 1,728 conversions at the three update counts.

\begin{figure*}[!t]
\centering\includegraphics[width=\textwidth]{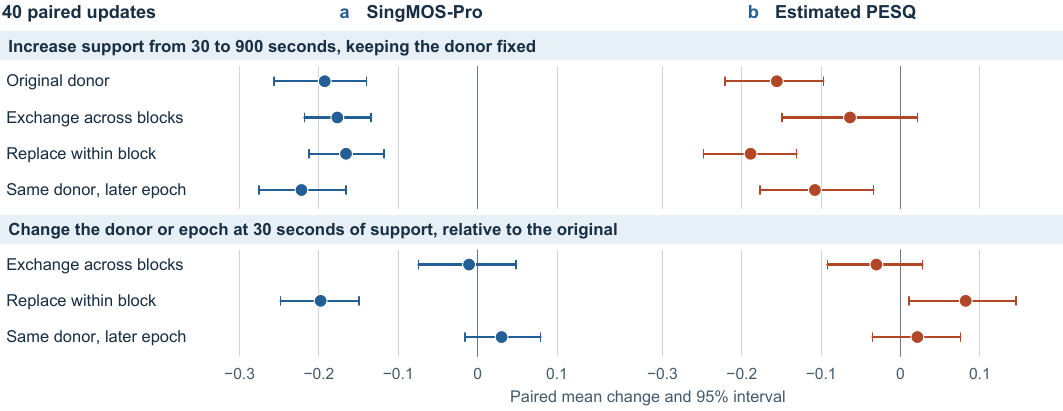}
\caption{Paired differences at update 40 on 16 recipients. The upper rows vary the amount of audio. The lower rows change the starting weights with 30 seconds of audio. Dots mark means and bars give pointwise 95\% intervals. The two columns retain the original score units.}
\label{m:boundaries}
\end{figure*}

\subsection{Changing the donor or the amount of audio}
The two quality predictors sometimes gave opposite answers even when we changed only the donor (Fig.~\ref{m:boundaries}). At 30 seconds, replacing the donor within the same block lowered $Q$ by 0.1979 $[-0.2485,-0.1494]$ and raised $P$ by 0.0821 $[0.0106,0.1452]$. Eight recipients showed this pattern, two gained on both measures and six lost on both. Exchanging donors across blocks lowered both means. A later checkpoint from the same donor raised both slightly, with intervals spanning zero.

\begin{table}[!t]
\centering\small
\caption{Longer support under each starting policy, 900 minus 30 seconds at update 40. The last column counts targets with lower $Q$.}
\label{m:four}
\setlength{\tabcolsep}{4pt}
\begin{tabular}{@{}lrrr@{}}\toprule
Start & $\Delta Q$ & $\Delta P$ & $Q$ down\\\midrule
Original & $-.1927$ & $-.1559$ & 16/16\\
Exchange across blocks & $-.1768$ & $-.0637$ & 16/16\\
Replace within blocks & $-.1659$ & $-.1890$ & 14/16\\
Later epoch, same donors & $-.2220$ & $-.1079$ & 16/16\\\bottomrule
\end{tabular}
\end{table}

When we held starting weights fixed and increased the available audio from 30 to 900 seconds, both mean quality predictions fell under all four policies (Table~\ref{m:four}). The interval for $P$ after the cross-block exchange included zero. Mean BYOL cosine rose by $+0.0101$ to $+0.0258$, with eight to twelve recipients gaining per condition. These are four comparisons on the same 16 recipients (\apptab{dir} gives intervals and paired changes).

\subsection{Testing the discrepancy on identical samples}
To hold the scoring window fixed, we extracted the central ten seconds of each of 288 conversions and gave both predictors the same 16-kHz samples. With 30 seconds of support and 40 updates, the within-block replacement still lowered $Q$ ($-0.1334$) and raised $P$ ($+0.1858$). Holding that donor fixed and extending support to 900 seconds again lowered both scores ($-0.2036$ in $Q$, $-0.2970$ in $P$).

We then moved the local amplitude envelopes of each pair closer together. A second edit brought the long-term spectra closer. Each preserved duration and restored the original overall level. We measured the envelope on 80-ms windows with a 20-ms hop and power in 18 frequency bands. Section~\ref{app:audio16} gives the filters and reverse edits. We also compared Whisper transcripts \cite{radford2023whisper}. On one input, 89 of 144 conversions yielded fewer than four tokens, limiting the value of that check.

Envelope matching reduced the separation between envelopes from 2.02 to 0.63 dB. The donor gap moved toward zero by 0.0569 in $Q$ and 0.0610 in $P$. For the second song the $Q$ gap crossed zero, from $-0.0573$ to $+0.0222$. Subtracting the envelope-matched differences from the spectrum-matched differences gave $-0.0482$ $[-0.0781,-0.0175]$ for $Q$ and $+0.0573$ $[0.0337,0.0796]$ for $P$. Both direct contrasts use 32,000 target draws within the two groups. For the change in support duration, the intervals comparing the two edits included zero.

\subsection{Identity under a second reference}
At the shortest and longest durations we also evaluated the models against a work held out of each singer's native training. We used that recording only as a reference for the two external queries. Under the original donor policy at update 40, the ECAPA gain from 900 versus 30 seconds was 0.0284 on this reference and 0.0249 on the reference used in the grid. Two targets changed direction. Requiring complete coverage of every scoring window left 14 common targets, with differences of 0.0213 and 0.0187 (\appfig{donors-target}). Across all four starting conditions the mean increase on the held-out work ranged from 0.0206 to 0.0493.

\subsection{Pitch and recording context}
The grid includes one female and one male source performer. Each recipient thus converted one recording from the same group and one from the other group, with melody and register also varying between songs. We shifted the cross-group performance by one octave for each recipient, keeping the seed fixed. At E20, increasing support from 30 to 900 seconds changed the shifted performance's singing score by $-0.1472$, a difference of $-0.0189$ $[-0.1119,0.0795]$ from the zero-shift contrast (Section~\ref{b-pitch} gives both directions).

The 16-kHz scoring inputs omit part of the signal. In the original 48-kHz outputs, energy at 8--24 kHz relative to 0.2--8 kHz rose by 0.77 dB from E1 to E20 on 30 seconds and fell by 0.46 dB from E3 to E20 on 900 seconds.

\section{Discussion}
\subsection{The value of saving intermediate checkpoints}
For a bank that keeps E200, we would first test the earlier checkpoints. Selection among the first ten gained 0.0573 in $Q$, compared with 0.0074 for continuing to E500 and keeping the last model. The value of longer training can lie between these endpoints, as N04's peak at E325 illustrates.

Full search cost 300 additional epochs even for singers whose selected checkpoint preceded E200. To stop early, we would have to predict the benefit of continuing before those later models exist. The number of minutes in the training set proved a poor guide even for the simpler choice between E200 and E500.

\subsection{Choosing the development tests}
At 110 conversions per singer we would screen candidates first to maximize mean SingMOS-Pro. T outscored W in the fixed-order validation and the duration-matched replay. Similarity fell slightly in the former, where T processed more audio, and rose slightly in the latter.

For gains on all three measures we would instead test every candidate on five songs with the similarity floor. With that floor, 46 singers improved on all three under W, 40 under T and 49 under Full. W and Full differed on this criterion for 23 singers. Under Full, the floor traded 0.0166 points of $Q$ for 0.0104 in target cosine on average.

\subsection{Transfer to another singer}
The checkpoint retained for direct use is a reasonable first candidate for transfer. We found an average improvement in predicted singing quality after adapting it to other voices. How broadly this finding applies depends on the unit of analysis. Giving the 96 recipients equal weight estimates the gain for a typical recipient in this bank. The 19 recipients of M001, however, tell us much more about that one model than about donors in general. Giving the twelve donors equal weight yielded a similar mean gain in $Q$ but an interval that included zero.

At 40 updates the 30-second runs had made 10--20 passes, while the 900-second runs still had unseen excerpts. On these 16 recipients and two English performances we would favor the shorter set for predicted quality at this budget. The similarity changes depended on the starting voice.

The two quality predictors agreed on the mean advantage of individual selection over E200 and the mean loss from longer support at 40 updates. They disagreed when we replaced the donor within a block. Bringing the amplitude envelopes closer narrowed both gaps on average, but the response varied across the two performances and several acoustic cues changed together. Which checkpoint a listener would prefer remains open.

\subsection{Data availability and overlap}
Our companion study, \emph{Separating Singer Initialization from Voice Matching in Few-Shot Singing Voice Conversion}, tests donor assignment. We study checkpoint choice and adaptation duration. Its 137 targets occur among our 138 singers. We share the native E200, E500 and development-selected baselines on 2,876 eligible pairs. Our transfer baseline also reuses the companion study's 30-second nearest-donor runs on 2,853 pairs with two seeds each.

On the common 75-singer subset (21 recordings, 1,575 pairs), native selection over E200 raised SingMOS-Pro ($Q$) by 0.0856 and predicted PESQ ($P$) by 0.0593. On those pairs, switching from generic weights to a nearby singer for 30-second adaptation raised $Q$ by 0.2316 and lowered $P$ by 0.3762. Our duration study contributed 288 conversions to the shared acoustic tests. Its 16 recipients are distinct from the 24 in the companion donor matrix.

The ancillary files contain coded scores and analysis scripts. We withhold recordings, converted vocals and model weights pending verification of public redistribution rights for the music and performances.

\section{Conclusion}
Although the mean training curve varied little after the first 100 epochs, individual development scores helped identify which model to keep. Even with the number of late choices fixed, assigning E500 to the singers whose recordings favored it improved predicted quality on new performances. Searching just the ten checkpoints through E200 captured most of the mean SingMOS-Pro gain available through E500. In the full search, requiring the selected checkpoint to preserve development similarity raised the number of singers improving on all three measures from 38 to 49.

After adaptation on 30 seconds of singing, the checkpoint selected for the donor's own voice outscored the same donor's E200 model on SingMOS-Pro for 65 of 96 recipients. To interpret such comparisons across amounts of material, we would report the update count alongside the epoch. At 40 updates both quality predictors favored 30 seconds over 900 on average under all four starting policies, while mean target cosine favored the longer set. At that point the optimizer had yet to see all 900 seconds even once.

\section*{Acknowledgments and tool use}
We are especially grateful to Qinan~Li for the inspiration and ideas shared in our many conversations about creating music. We thank Xiuzhen~Duan, Haijuan~Yuan, Yujie~Tian, and Yueting~Xiong for their support and feedback.

The lead researcher conceived the study, initiated each experiment, led its design and verified the reported results. We used ChatGPT and Codex (OpenAI) to write code for training, evaluation, statistical analysis and plotting, automate cloud job submission and monitoring, and cross-check numerical results. The tools also assisted with literature searches, protocol refinement and the drafting and revision of the abstract, main text, figure captions and supplement.

\begingroup
\interlinepenalty=10000
\raggedright
\setlength{\emergencystretch}{2em}
\IEEEtriggeratref{18}


\endgroup
\clearpage
\makeatletter
\setlength{\textwidth}{502pt}
\setlength{\textheight}{686pt}
\setlength{\topmargin}{-42pt}
\setlength{\headheight}{13pt}
\setlength{\headsep}{13pt}
\setlength{\footskip}{24pt}
\setlength{\oddsidemargin}{-16pt}
\setlength{\evensidemargin}{-16pt}
\onecolumn
\def\ps@suppl{%
\def\@oddhead{\color{teal}\small\textsc{Checkpoint selection and adaptation dynamics}\hfil\color{ink}\hyperlink{page.1}{Article}\enspace / \enspace\hyperref[sup:start]{Appendix index}\enspace / \enspace\thepage}%
\let\@evenhead\@oddhead
\def\@oddfoot{}\let\@evenfoot\@oddfoot}
\pagestyle{suppl}
\setlength{\parindent}{0pt}
\setlength{\parskip}{3.7pt}
\def\normalsize{\@setfontsize\normalsize{10.6pt}{13pt}\abovedisplayskip=6pt\belowdisplayskip=6pt\abovedisplayshortskip=1pt\belowdisplayshortskip=4pt}
\def\small{\@setfontsize\small{9.6pt}{11.4pt}}
\def\footnotesize{\@setfontsize\footnotesize{9pt}{10.5pt}}
\normalsize
\raggedbottom
\setcounter{figure}{0}\setcounter{table}{0}\setcounter{section}{0}
\setcounter{subsection}{0}\setcounter{subsubsection}{0}
\def\thefigure{S\arabic{figure}}
\def\thetable{S\arabic{table}}
\def\theHfigure{sup.\arabic{figure}}
\def\theHtable{sup.\arabic{table}}
\def\thesection{S\arabic{section}}
\def\thesubsection{\thesection.\arabic{subsection}}
\def\thesubsubsection{\thesubsection.\arabic{subsubsection}}
\def\theHsection{sup.\arabic{section}}
\def\theHsubsection{\theHsection.\arabic{subsection}}
\def\theHsubsubsection{\theHsubsection.\arabic{subsubsection}}
\def\section{\@startsection{section}{1}{0pt}{-7pt}{5pt}{\color{ink}\fontsize{15pt}{17.6pt}\selectfont\bfseries\raggedright}}
\def\subsection{\@startsection{subsection}{2}{0pt}{-7pt}{3pt}{\color{ink}\fontsize{12.5pt}{14.5pt}\selectfont\bfseries\raggedright}}
\def\subsubsection{\@startsection{subsubsection}{3}{0pt}{-6pt}{3pt}{\color{teal}\fontsize{11pt}{13pt}\selectfont\bfseries\raggedright}}
\def\@seccntformat#1{\textcolor{teal}{\csname the#1\endcsname}\quad}
\renewcommand{\paragraph}[1]{\par\smallskip\noindent\textbf{#1}\enspace\ignorespaces}
\renewcommand{\figurename}{Fig.}
\renewcommand{\tablename}{Table}
\def\fnum@figure{\figurename~\thefigure}
\def\fnum@table{\tablename~\thetable}
\long\def\@makecaption#1#2{\par\vspace{2pt}\noindent\parbox{\linewidth}{\small\raggedright\textcolor{teal}{\textbf{#1.}}\enspace #2\strut}\par\vspace{3pt}}
\newenvironment{suppfig}{\par\smallskip\noindent\begin{minipage}{\linewidth}\def\@captype{figure}\normalfont\normalsize\centering\setlength{\parskip}{0pt}}{\end{minipage}\par\smallskip}
\newenvironment{supptab}{\par\smallskip\noindent\begin{minipage}{\linewidth}\def\@captype{table}\normalfont\small\centering\setlength{\parskip}{0pt}}{\end{minipage}\par\smallskip}
\makeatother
\newcommand{\shead}[1]{\par\noindent\textcolor{teal}{\small\bfseries #1}\par}
\newcommand{\supref}[4]{\par\noindent\makebox[27pt][l]{\textcolor{teal}{\bfseries\ref{#1}}}\makebox[243pt][l]{\hyperref[#1]{#2}}\makebox[100pt][l]{\fontsize{8.4pt}{9.8pt}\selectfont #3}\makebox[108pt][l]{\fontsize{8.4pt}{9.8pt}\selectfont #4}\makebox[23pt][r]{\pageref{#1}}\par}
\newcommand{\supfields}{\par\smallskip\noindent\makebox[270pt][l]{\textbf{Section}}\makebox[100pt][l]{\textbf{Figures}}\makebox[108pt][l]{\textbf{Tables}}\makebox[23pt][r]{\textbf{Page}}\par}
\newcommand{\sdivider}[1]{\vskip4pt\noindent{\color{ink}\bfseries #1}\par\vspace{1pt}\hrule height .25pt\vspace{1pt}}
\phantomsection\label{sup:start}
\pdfbookmark[1]{Supplementary material}{supplement-contents}
{\color{teal}\small\bfseries SUPPLEMENTARY MATERIAL\par}
{\fontsize{18pt}{21pt}\selectfont\color{ink}\bfseries Checkpoint Selection and Adaptation Dynamics in Singing Voice Conversion Banks\par}
$Q$ denotes SingMOS-Pro, $P$ the speech model's estimate of PESQ and $S$ the BYOL target cosine. The 96 original trajectories form the main evaluation set. The duration study uses 16 of those singers. Each appendix entry links to the corresponding experiment.
\par\noindent\begin{minipage}{\linewidth}\small\setlength{\parskip}{2.85pt}\supfields
\sdivider{Eligibility and checkpoint selection}
\supref{app:protocol-b}{Bank construction and eligibility}{}{Table~\ref{tab:split-audit}\hspace{2.7pt}\ref{tab:weightsB}}
\supref{b-p-by-target}{Coded results by singer and policy}{}{Table~\ref{tab:dist96}}
\supref{b-complete}{Score coverage and selection bias}{Fig.~\ref{fig:guard-change}}{Table~\ref{tab:pcoverage}\hspace{2.7pt}\ref{tab:b-extra-p}}
\supref{b-guard}{Intermediate epochs and the similarity floor}{Fig.~\ref{fig:cap-retention}}{Table~\ref{tab:common-policy}\hspace{2.7pt}\ref{tab:cap-supplement}}
\supref{b-two}{Personalized choice between two epochs}{Fig.~\ref{fig:epoch-assignment}\hspace{2.7pt}\ref{fig:binary-agree}}{Table~\ref{tab:binaryP}}
\supref{app:size}{Training volume and validation performance}{Fig.~\ref{fig:size-volume}}{}
\supref{app:sensitivity}{Sensitivity to the source voice}{}{Table~\ref{tab:native-levels}}
\supref{b-cohort}{New singers on the same recordings}{Fig.~\ref{fig:ends}}{Table~\ref{tab:extension}\hspace{2.7pt}\ref{tab:ends}}
\supref{b-extra}{Prior uses and differences across intakes}{}{Table~\ref{tab:b-history}\hspace{2.7pt}\ref{tab:b-42}}
\sdivider{Probe schedules and transfer}
\supref{b-replay}{Probes on held-out source performers}{Fig.~\ref{fig:probe}}{Table~\ref{tab:probes110}}
\supref{b-screen}{Screening at a fixed budget}{}{Table~\ref{tab:screen-review}\hspace{2.7pt}\ref{tab:fixed}\hspace{2.7pt}\ref{tab:fullbudget}}
\supref{sec:subsets}{Uniformly drawn probe sets}{}{Table~\ref{tab:mc}}
\supref{b-after}{Rankings after checkpoint selection}{Fig.~\ref{fig:top}}{Table~\ref{tab:validation-choice}}
\supref{b-opening-order}{Changing the two opening performances}{}{Table~\ref{tab:b-order}\hspace{2.7pt}\ref{tab:b-alts}}
\supref{b-seconds}{Matching the duration of trial conversions}{Fig.~\ref{fig:b-replay}}{Table~\ref{tab:b-time}}
\supref{b-donors}{Transfer from a retained checkpoint}{Fig.~\ref{fig:reuse}}{Table~\ref{tab:donor-epoch}}
\sdivider{Support duration and update count}
\supref{app:dosemethods}{Support, checkpoints and identity references}{}{}
\supref{sec:duration}{Averaging over support, seed and performance}{}{Table~\ref{tab:dosemain}}
\supref{b-by-voice}{Duration effects by recipient}{Fig.~\ref{fig:targets}}{}
\supref{app:gridtargets}{Duration and epoch contrasts on D01--D16}{}{Table~\ref{tab:targets}}
\supref{b-clock}{The first epochs in update time}{Fig.~\ref{fig:step-axis}}{Table~\ref{tab:upoints}}
\supref{b-equal}{Matching the optimization budget}{Fig.~\ref{fig:matched}}{Table~\ref{tab:steps}}
\supref{b-pitch}{Pitch and transposition controls}{}{Table~\ref{tab:d16-label}\hspace{2.7pt}\ref{tab:octave}}
\supref{b-warmup}{Learning rate in the first 100 updates}{Fig.~\ref{fig:ramp}}{Table~\ref{tab:warmup}}
\supref{sec:bridge}{Donor groups at a fixed update count}{}{Table~\ref{tab:d16blockaudit}}
\supref{app:timed}{Matched comparisons across four starts}{}{Table~\ref{tab:altbudget}\hspace{2.7pt}\ref{tab:dir}}
\sdivider{Predictors and reference sensitivity}
\supref{sec:donorconflict}{Identity checks with a second reference}{Fig.~\ref{fig:donors-target}}{}
\supref{sec:withinwave}{Central windows and paired edits}{}{Table~\ref{tab:wave16}}
\supref{app:audio16}{Waveform and content checks}{}{Table~\ref{tab:corruption16}\hspace{2.7pt}\ref{tab:edit16}}
\supref{app:joint}{Stability of paired score differences}{}{Table~\ref{tab:joint}}
\end{minipage}

\clearpage
\section{Bank construction and eligibility}\label{app:protocol-b}
\paragraph{Source material and eligibility.}
We linked two intakes of 32 and 64 eligible trajectories by singer and training record, removing duplicate identities. The bank uses separated vocal stems from a restricted collection of songs supplied for research. The 751 archived separation jobs (five to fifteen per singer) count processing runs, and several recordings can share a composition. Per singer, 21.1 to 47.9 minutes of stems including silence yielded 297--720 retained slices for training in batches of eight. Reference excerpts lasted ten seconds for 66 singers, fifteen seconds for ten and twenty seconds for twenty.

\begin{supptab}\centering\small
\caption{Number of input performances by catalog label. Each performance appears on one side of the selection split. Source performers are disjoint across the two rows.}
\label{tab:split-audit}
\setlength{\tabcolsep}{4.6pt}
\begin{tabular}{@{}lrrrrrr@{}}\toprule
Panel & Mandarin & Cantonese & English & Japanese & Korean & Total\\\midrule
Development & 7 & 3 & 4 & 3 & 3 & 20 \\
Validation & 13 & 3 & 5 & 5 & 4 & 30 \\
\bottomrule\end{tabular}
\end{supptab}

We used normalized artist metadata to allocate recordings and exclude each target's own performances, removing four pairs on each side of the split. Different recordings of the same composition can fall on opposite sides. Section~\ref{app:dosemethods} describes reference selection for the adaptation grid.

\paragraph{Coverage of the second predictor.}
We linked the quality predictions by target, input and epoch, verifying that both scores refer to the same waveform. All six native policies cover the 2,876 eligible pairs. Section~\ref{b-complete} compares selected subsets with the full panel.

\begin{supptab}\centering\small
\caption{Measurement weights identified by the first 20 hexadecimal digits of the SHA-256 file digest. The input-window tests use the same quality models as the archived comparisons.}
\label{tab:weightsB}
\setlength{\tabcolsep}{12pt}
\begin{tabular}{@{}ll@{}}\toprule
Model & Weight fingerprint\\\midrule
Singer BYOL & \texttt{e658943ca6ec063cbdaf} \\
SingMOS-Pro & \texttt{85be234135b95d026426} \\
SSL backbone & \texttt{ba1dd46c4bfc9588b667} \\
ECAPA-TDNN & \texttt{0575cb64845e6b9a10db} \\
SQUIM Objective & \texttt{2c54586fea83fb5eb539} \\
\bottomrule\end{tabular}
\end{supptab}

\paragraph{Reproduction and data governance.}
The RVC revision appears in \cite{rvc}. The waveform controls used PyTorch and TorchAudio 2.4.1 on CPU. The numerical analysis uses coded singers and fixed choices. The submission excludes raw performances, voice models, singer embeddings, transcripts and identity mappings. Access for research confers no public release rights for those assets. Reproduction of conversions requires separately authorized material. Vocal separation can retain accompaniment or backing singers, and archive eligibility can select for better recorded or better represented voices.

\clearpage
\section{Coded results by singer and policy}\label{b-p-by-target}\label{app:fixed-choices}\label{b-byprobe}\label{b-means}\label{app:grid}
The \texttt{anc/} directory supplies coded scores and the programs that aggregate them. Codes N01--N96 identify the original singers, sixteen of whom also appear as D01--D16 in the duration grid. The extension uses separate codes for new singers.

\subsection{One record per singer and retention rule}
\texttt{B\_native\_96x6\_policies.csv} has 576 rows. Each gives the selected epoch, number of eligible inputs, absolute $Q$, $P$ and $S$, and paired differences from E200. Cap searches the first ten checkpoints and Full all 22. Floor applies the E200 similarity threshold to Full on development performances. The three fixed policies keep E200, E500 or the shared E450. Coincident decisions use the same validation output.

\begin{supptab}\centering
\caption{Distribution of validation gains over E200 on 96 targets. The first two columns count selected epochs. The three right columns are quartiles of the per-singer change in $Q$, including zero for singers who retained E200.}
\label{tab:dist96}
\begin{tabular}{@{}lrrrrr@{}}\toprule
Policy & Kept E200 & Later than E200 & 25th & Median & 75th\\\midrule
E500 & 0 & 96 & $-0.0384$ & $+0.0034$ & $+0.0436$ \\
Shared E450 & 0 & 96 & $-0.0352$ & $+0.0193$ & $+0.0581$ \\
Cap & 13 & 0 & $+0.0000$ & $+0.0557$ & $+0.0897$ \\
Full & 1 & 60 & $+0.0385$ & $+0.0775$ & $+0.1157$ \\
Floor & 14 & 61 & $+0.0050$ & $+0.0614$ & $+0.1023$ \\
\bottomrule\end{tabular}
\end{supptab}

\subsection{Choice, validation and transfer}
After self-exclusion the development grid has 42,152 observations in \texttt{B\_development.csv}. \texttt{B\_native\_pairs.csv} records each policy on 2,876 eligible target--recording pairs. Average across inputs within each singer before comparing policies across singers.

\texttt{B\_probe\_schedules\_96.csv} gives the epochs and changes from E200 for six schedules. The suffix \texttt{\_floor} marks a similarity constraint. \texttt{B\_probe\_validation\_pairs.csv} gives paired outcomes. \texttt{B\_transfer.csv} supports both recipient and donor weighting after excluding performances by either singer.

\subsection{Duration grid}
The 768 rows in \texttt{B\_duration\_grid\_16x8x6.csv} each average six observations. The file \texttt{B\_duration\_summary.csv} reports 48 cell means, between-singer sample standard deviations and median update counts. Individual runs appear in \texttt{B\_duration\_observations.csv}. Compare runs at fixed updates using \texttt{B\_equal\_updates.csv}.

Run \texttt{python reproduce\_tables.py} from \texttt{anc/} for Tables I--VI and \texttt{python stability.py} for sign stability. Each program uses Python and NumPy. The file guide describes keys, weighting and random streams.

\paragraph{Shared runs.}
The E200 transfer baseline reuses the companion study's 192 adapted checkpoints trained on 30 seconds per recipient. Removing 23 donor performances from the 2,876 eligible pairs left 2,853 pairs scored under two seeds each (5,706 outputs). The two studies identify the same checkpoints in their weight manifests.

\clearpage
\section{Score coverage and selection bias}\label{b-complete}\label{b-coverage}
\begin{supptab}\centering\small
\caption{Coverage and selection. The subset comprises singers for whom the same epoch already had a speech prediction under a different decision rule. Values are mean differences from E200. The complete row weights all 96 singers equally.}
\label{tab:pcoverage}
\setlength{\tabcolsep}{5pt}
\begin{tabular}{@{}llrrrrr@{}}\toprule
Policy & $P$ coverage & Targets & Pairs & $\Delta Q$ & $\Delta P$ & $\Delta S$\\\midrule
E500 & Selected subset & 10 & 299 & $+0.0759$ & $+0.0533$ & $+0.0162$ \\
E500 & Complement & 86 & 2,577 & $-0.0006$ & $+0.0098$ & $+0.0065$ \\
E500 & \textbf{Complete} & 96 & 2,876 & $+0.0074$ & $+0.0143$ & $+0.0075$ \\
\midrule
Full & Selected subset & 74 & 2,217 & $+0.0890$ & $+0.0610$ & $+0.0080$ \\
Full & Complement & 22 & 659 & $+0.0542$ & $+0.0345$ & $+0.0044$ \\
Full & \textbf{Complete} & 96 & 2,876 & $+0.0810$ & $+0.0549$ & $+0.0071$ \\
\bottomrule\end{tabular}
\end{supptab}

\begin{supptab}
\caption{Paired means over the original 96 singers. Above the line, the comparator is E200. Below it, the comparator appears in the row label. Counts use unrounded singer means. The final column requires a strict gain on $Q$, $P$ and $S$.}
\label{tab:b-extra-p}
\setlength{\tabcolsep}{5.6pt}
\begin{tabular}{@{}lrrrrrr@{}}\toprule
Rule or contrast & $\Delta Q$ & $\Delta P$ & $\Delta S$ & 95\% interval for $\Delta P$ & $Q,P$ up & All up\\\midrule
Chosen by E200 & $+.0573$ & $+.0446$ & $+.0002$ & $[+.0221, +.0696]$ & 47 & 23\\
Shared E450 & $+.0139$ & $+.0191$ & $+.0066$ & $[-.0005, +.0389]$ & 37 & 29\\
Full & $+.0810$ & $+.0549$ & $+.0071$ & $[+.0342, +.0787]$ & 64 & 38\\
Full with floor & $+.0644$ & $+.0422$ & $+.0175$ & $[+.0237, +.0631]$ & 51 & 49\\\midrule
Full $-$ choice by E200 & $+.0238$ & $+.0104$ & $+.0070$ & $[-.0054, +.0262]$ & 29 & 19\\
Full $-$ shared E450 & $+.0671$ & $+.0359$ & $+.0005$ & $[+.0159, +.0576]$ & 54 & 30\\
Floor $-$ Full & $-.0166$ & $-.0128$ & $+.0104$ & $[-.0270, +.0011]$ & 9 & 9\\\bottomrule
\end{tabular}
\end{supptab}

\begin{suppfig}
\includegraphics[width=.99\linewidth]{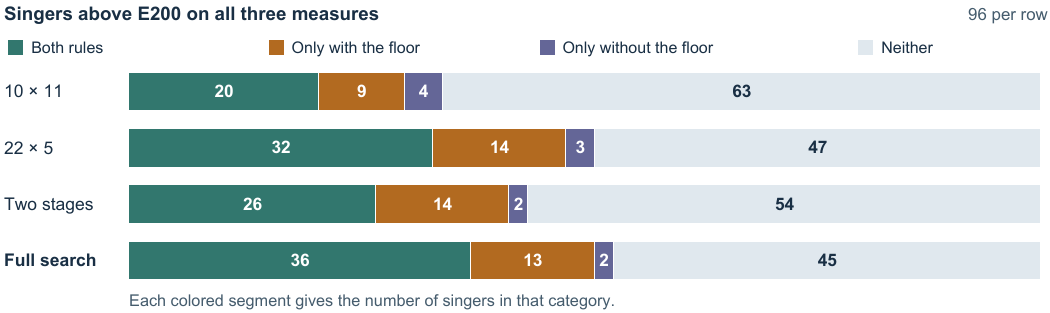}
\caption{Which singers improve under both versions of a rule? For each row we compare two choices against the same E200. The floor requires development BYOL cosine at least as high as the singer's E200 value. The last row uses the complete development set.}
\label{fig:guard-change}
\end{suppfig}

The first ten singers with E500 scores account for 299 of 2,876 pairs. Using only that subset would overstate the average gain on both quality measures, even with the development choices fixed. Of the 64 singers who gained on both measures under Full, 48 also did so under Floor. The two rules shared 36 singers who improved on all three measures.

\clearpage
\section{Intermediate epochs and the similarity floor}\label{b-guard}
\begin{supptab}\centering
\caption{Scores on the same 30 validation inputs. Q denotes SingMOS, S denotes BYOL cosine and both counts singers who beat their own E200 on both measures. Each row includes 96 singers and 2,876 eligible singer--recording pairs.}
\label{tab:common-policy}
\small\setlength{\tabcolsep}{4pt}
\begin{tabular}{@{}lrrrrr@{}}\toprule
Retention rule & Q & S & $\Delta$Q & $\Delta$S & Both \\\midrule
Fixed E200 & 3.5963 & 0.6680 & -- & -- & -- \\
Shared E450 & 3.6103 & 0.6746 & $+0.0139$ & $+0.0066$ & 38 \\
Fixed E500 & 3.6037 & 0.6755 & $+0.0074$ & $+0.0075$ & 32 \\
Select through E200 & 3.6536 & 0.6682 & $+0.0573$ & $+0.0002$ & 32 \\
Select through E500 & 3.6774 & 0.6751 & $+0.0810$ & $+0.0071$ & 49 \\
Constrained selection & 3.6608 & 0.6855 & $+0.0644$ & $+0.0175$ & 71 \\
\bottomrule\end{tabular}
\end{supptab}

Ten singers selected the shared epoch E450 individually. The development similarity floor changed 45 of 96 selections. On those 45, the changes relative to unconstrained selection were $-0.0354$ in $Q$ and $+0.0221$ in $S$. Three of the 96 fell below their E200 similarity on validation despite the floor.

\begin{supptab}\centering\small
\caption{Supplementary native comparisons. Q measures SingMOS. S measures BYOL. Counts give positive changes in target averages. Coincident checkpoints contribute a paired zero.}
\label{tab:cap-supplement}
\setlength{\tabcolsep}{4.5pt}
\begin{tabular}{lrrrrr}\toprule
Contrast & Targets & $\Delta$Q & Q up & $\Delta$S & S up \\\midrule
Pick up to E200 vs E200 & 96 & $+0.0573$ & 69 & $+0.0002$ & 38 \\
Pick up to E500 vs pick up to E200 & 96 & $+0.0238$ & 44 & $+0.0070$ & 40 \\
\bottomrule\end{tabular}\end{supptab}

\begin{suppfig}
\centering\includegraphics[width=.99\linewidth]{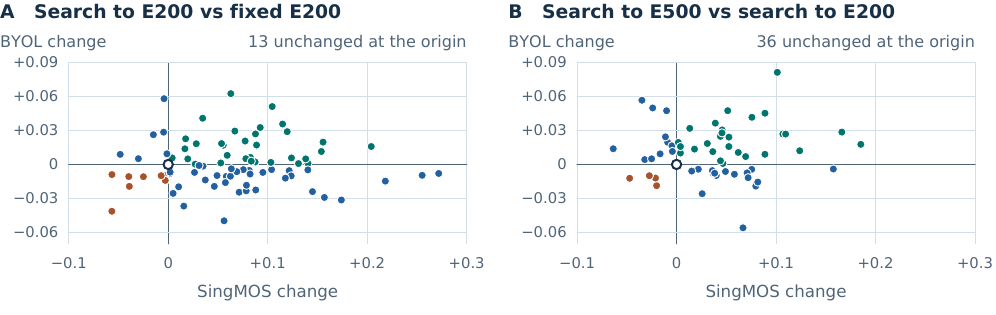}
\caption{Incremental changes on the 30 validation songs. Each filled dot is one singer. Green denotes gains on both metrics, brown denotes declines on both, and blue denotes opposite directions. The open circle groups identical checkpoint choices.}
\label{fig:cap-retention}
\end{suppfig}

\clearpage
\section{Personalized choice between two epochs}\label{b-two}
\begin{suppfig}
\centering\includegraphics[width=.99\linewidth]{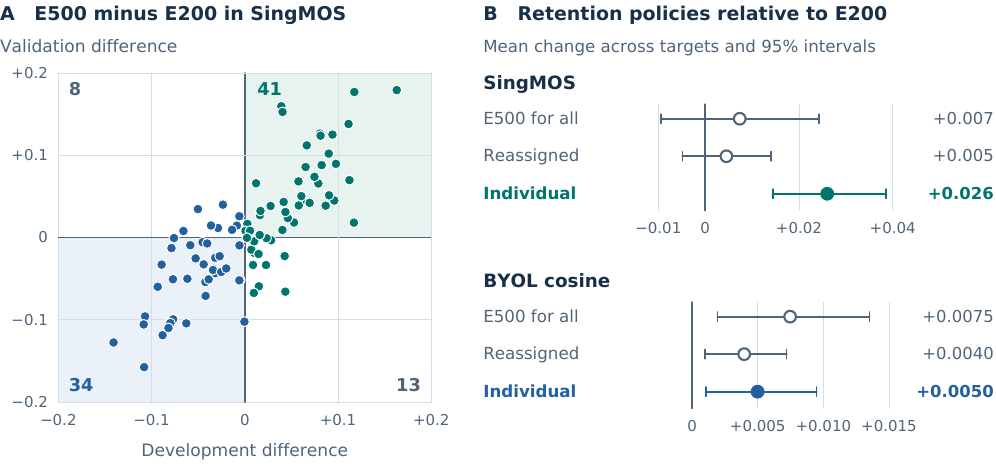}
\caption{The binary retention test. A shows the same target's mean E500 minus E200 difference on the two panels. Shading marks agreement in direction. Numbers count targets in each quadrant. B compares three policies with E200 on held-out songs. Intervals resample target and source singers, with assignment frequencies held fixed.}
\label{fig:epoch-assignment}
\end{suppfig}

\begin{suppfig}\centering
\includegraphics[width=\linewidth]{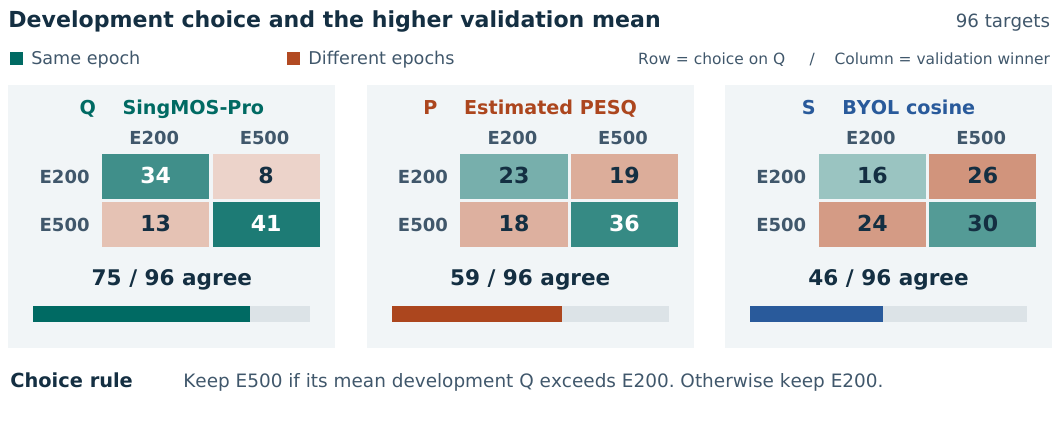}
\caption{Where the development decision transfers. Rows are fixed across all three panels. Each entry counts singers. Diagonal cells indicate that the development choice also has the higher validation mean among E200 and E500. No ties occurred in these comparisons.}
\label{fig:binary-agree}
\end{suppfig}

\begin{supptab}\centering\small
\caption{Paired gains of the individualized two-epoch rule. The last column holds the proportion receiving E500 fixed within each eligible block and performance. Intervals use the same 16,000 crossed draws across outcomes.}
\label{tab:binaryP}
\setlength{\tabcolsep}{7pt}
\begin{tabular}{@{}lrr@{}}\toprule
Validation outcome & Versus E200 [95\% interval] & Versus reshuffling [95\% interval]\\\midrule
SingMOS-Pro & $+0.0260$ $[0.0145,0.0387]$ & $+0.0215$ $[0.0153,0.0281]$ \\
Estimated PESQ & $+0.0190$ $[0.0043,0.0343]$ & $+0.0111$ $[0.0016,0.0206]$ \\
BYOL cosine & $+0.0050$ $[0.0011,0.0094]$ & $+0.0010$ $[-0.0016,0.0038]$ \\
\bottomrule\end{tabular}
\end{supptab}

\clearpage
\section{Training volume and validation performance}\label{app:size}
Gross stem duration (21.1--47.9 minutes) correlated with batch attempts per epoch (39--90 at batch size eight, $r=0.92$). We tested whether either measure alone could identify singers likely to benefit from E500.

\paragraph{Prediction for a held-out singer.}
Holding out one singer at a time, we used the other 95 singers' mean development differences in SingMOS between E500 and E200, one response per singer. We excluded each singer's own performances and any recording by the held-out singer. We fit a common mean and two separate linear regressions with intercepts. Each rule chose E500 for a positive predicted change. Fig.~\ref{fig:epoch-assignment} gives the comparison based on the singer's own trial conversions.

\begin{suppfig}
\centering\includegraphics[width=.99\linewidth]{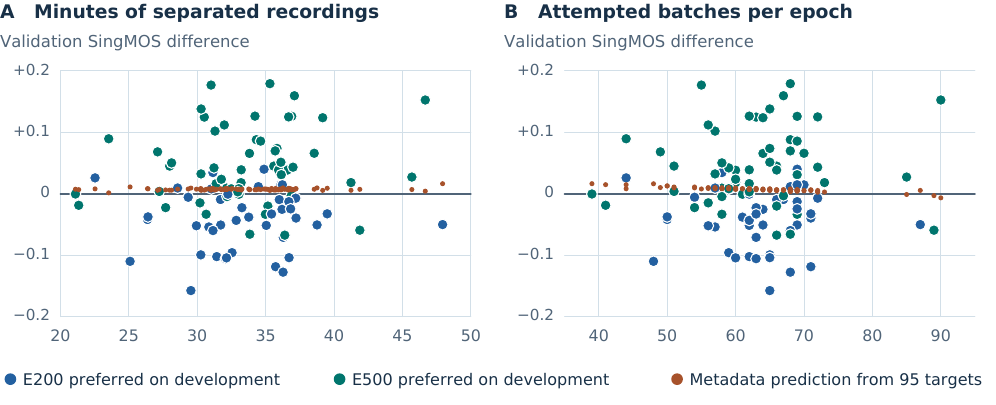}
\caption{Each large dot gives a singer's mean E500 minus E200 SingMOS on the validation panel. Color marks the choice from that singer's development scores. Small brown dots show the estimated gain from each metadata rule, fitted on other singers. Both panels use the same targets.}
\label{fig:size-volume}
\end{suppfig}

\begin{center}
\small
\begin{tabular}{lrrrr}
\toprule
Decision input & E500 picks & Correct direction & $\Delta$SingMOS & $\Delta$BYOL\\
\midrule
Mean across other targets & 96 & 49 & $+0.0074$ & $+0.0075$\\
Stem minutes & 96 & 49 & $+0.0074$ & $+0.0075$\\
Batches per epoch & 93 & 48 & $+0.0061$ & $+0.0071$\\
Target's development scores & 54 & 75 & $+0.0260$ & $+0.0050$\\
\bottomrule
\end{tabular}
\end{center}

All four rows use 96 targets. Correct direction means selecting the checkpoint with higher validation SingMOS. Changes compare each decision with fixed E200. Target-specific selection gained $0.0187$ $[0.0098,0.0284]$ over the duration rule and $0.0199$ $[0.0107,0.0302]$ over the batch rule in SingMOS. Corresponding BYOL changes were $-0.0025$ and $-0.0021$.

\paragraph{Reassignment within strata.}
The individual rule gained 0.0217 SingMOS points over reassigning epoch labels within sex and duration quartiles, and 0.0207 when we used sex and batch-count quartiles. These descriptive checks condition on the fitted rules and the original panel. Each singer supplied one recording set, so duration varied only between singers. We did not fit nonlinear predictors.

\clearpage
\section{Sensitivity to the source voice}\label{app:sensitivity}
Without pitch transposition, a song outside a target's register might favor a different checkpoint. As a coarse proxy for register, we compared source and target sex labels from roster metadata and artist credits. After self-exclusion, the labels agreed for 1,436 target--song pairs and differed for 1,440.

\begin{supptab}\centering
\caption{Absolute levels for the native checkpoint policies. Q denotes SingMOS and S denotes target-reference BYOL cosine. Within each column, average eligible performances per target first, then give all 96 singers equal weight. Selection uses only the development panel.}
\label{tab:native-levels}
\small\setlength{\tabcolsep}{3.1pt}
\begin{tabular}{@{}lrrrrrrrr@{}}\toprule
&\multicolumn{2}{c}{Development}&\multicolumn{2}{c}{Validation}&\multicolumn{2}{c}{Same label}&\multicolumn{2}{c}{Different labels}\\
\cmidrule(lr){2-3}\cmidrule(lr){4-5}\cmidrule(lr){6-7}\cmidrule(lr){8-9}
Policy & Q & S & Q & S & Q & S & Q & S\\\midrule
Fixed E200 & 3.701 & 0.7016 & 3.596 & 0.6680 & 3.646 & 0.6888 & 3.567 & 0.6496 \\
Fixed E500 & 3.708 & 0.7064 & 3.604 & 0.6755 & 3.658 & 0.6935 & 3.570 & 0.6592 \\
Best through E200 & 3.767 & 0.7021 & 3.654 & 0.6682 & 3.694 & 0.6881 & 3.632 & 0.6509 \\
Best through E500 & 3.791 & 0.7070 & 3.677 & 0.6751 & 3.725 & 0.6944 & 3.649 & 0.6580 \\
\bottomrule\end{tabular}\end{supptab}

Relative to E200, individualized selection over the full grid gained $+0.0791$ SingMOS on the same-label inputs and $+0.0812$ on the other inputs. The corresponding BYOL changes were $+0.0056$ and $+0.0084$. The difference in quality gains between different-label and same-label inputs was $+0.0021$ $[-0.0187, 0.0230]$. We resampled the 17 source singers and the targets within their two blocks, retaining all songs from each sampled source. Leaving out one source singer at a time gave differences from $-0.0003$ to $+0.0047$.

Both groups gained in predicted quality, with the interval for the difference extending to either side of zero. The song and performer vary together, and singers with different labels can share a register.

\paragraph{Training and probe costs.}
With all 20 recordings eligible, testing ten checkpoints takes 200 conversions per singer and testing 22 takes 440. A bank that already trains through E200 can test the first ten without further training. Continuing to E500 brings the epoch count to 2.5 times the original total under the same sampler. Elapsed time and cost also depend on the hardware change, failed updates, checkpoint export and probe evaluation.

\paragraph{Generalization target.}
This comparison tests a singer's checkpoint on new performances. The transfer experiment asks whether the same choice helps a different singer after adaptation, keeping donor identity fixed while changing the donor epoch.

\clearpage
\section{New singers on the same recordings}\label{b-cohort}\label{app:addsingers}
The five intakes in Fig.~\ref{m:other42} correspond to Q01--Q03, R01--R13, H01--H10, N+01--N+13 and N+14--N+16. The plus sign distinguishes the fourth and fifth intakes from the original bank. The file \texttt{B\_extension\_42.csv} reports every singer's choices and paired changes.

\begin{supptab}\centering
\caption{Paired changes from E200 on validation recordings. The standard deviation describes singers. Joint counts require gains on both $Q$ and $S$. The last two columns give changes for two alternative policies.}
\label{tab:extension}
\small\setlength{\tabcolsep}{4.0pt}
\begin{tabular}{@{}lrrrrrrrr@{}}
\toprule
& &\multicolumn{5}{c}{Select through E500}&\multicolumn{2}{c}{$\Delta Q$ vs E200}\\
\cmidrule(lr){3-7}\cmidrule(l){8-9}
Group & $n$ & $\Delta Q$ & SD & $\Delta S$ & $Q$ up & Joint & Capped & E500\\\midrule
Original & 96 & $+.0810$ & $.0629$ & $+.0071$ & 86 & 49 & $+.0573$ & $+.0074$ \\
Intake 1 & 3 & $+.0729$ & $.0316$ & $+.0004$ & 3 & 2 & $+.0438$ & $-.0313$ \\
Intake 2 & 13 & $+.0759$ & $.0596$ & $+.0009$ & 11 & 8 & $+.0603$ & $-.0235$ \\
Intake 3 & 10 & $+.0969$ & $.0352$ & $+.0004$ & 10 & 4 & $+.0844$ & $-.0155$ \\
Intake 4 & 13 & $+.0589$ & $.0700$ & $+.0040$ & 9 & 3 & $+.0405$ & $-.0107$ \\
Intake 5 & 3 & $+.0399$ & $.0331$ & $-.0156$ & 3 & 1 & $+.0339$ & $-.0390$ \\
\bottomrule
\end{tabular}
\end{supptab}

\begin{suppfig}
\centering\includegraphics[width=.98\linewidth]{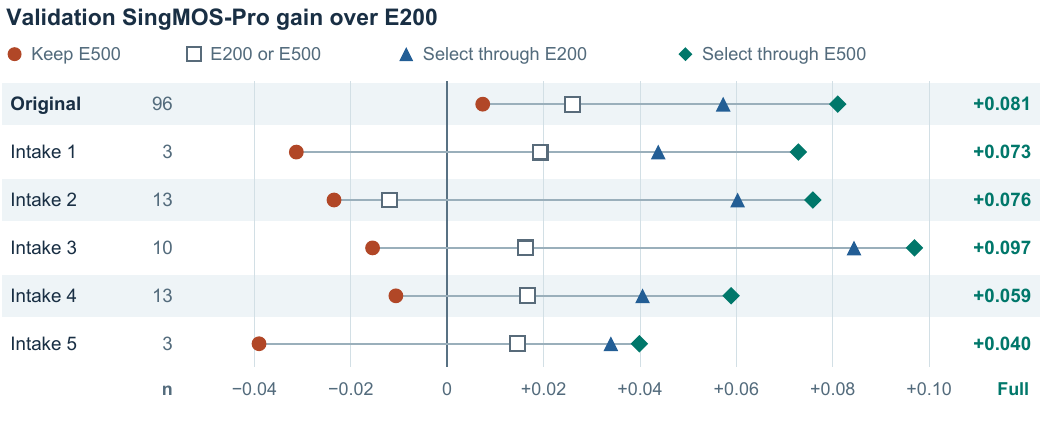}
\caption{Mean change for each retention rule by intake. Each line connects four means, with no uncertainty interpretation. Full chooses among all 22 epochs. The last intake contains three singers.}
\label{fig:ends}
\end{suppfig}

\begin{supptab}\centering\small
\caption{Full search versus a choice between E200 and E500. Correct counts the singers for whom development selected the endpoint with higher validation $Q$. The last four columns compare Full with that choice, including ties.}
\label{tab:ends}
\setlength{\tabcolsep}{4.7pt}
\begin{tabular}{@{}lrrrrrrr@{}}\toprule
& &\multicolumn{2}{c}{Gain in $Q$}&\multicolumn{4}{c}{Full minus two}\\
\cmidrule(lr){3-4}\cmidrule(l){5-8}
Group & Correct & Two & Full & $\Delta Q$ & $\Delta S$ & $Q$ up & Ties\\\midrule
Original & 75/96 & $+.0260$ & $+.0810$ & $+.0550$ & $+.0022$ & 79 & 6 \\
Intake 1 & 3/3 & $+.0193$ & $+.0729$ & $+.0536$ & $+.0071$ & 3 & 0 \\
Intake 2 & 7/13 & $-.0119$ & $+.0759$ & $+.0878$ & $-.0031$ & 12 & 0 \\
Intake 3 & 10/10 & $+.0163$ & $+.0969$ & $+.0806$ & $+.0003$ & 10 & 0 \\
Intake 4 & 10/13 & $+.0166$ & $+.0589$ & $+.0423$ & $+.0045$ & 7 & 5 \\
Intake 5 & 3/3 & $+.0145$ & $+.0399$ & $+.0253$ & $-.0176$ & 3 & 0 \\
\bottomrule\end{tabular}

\end{supptab}

The original 96 and 42 subsequent trajectories contribute 60,720 development cells and 24,840 validation policy cells from 18,930 distinct validation outputs. Excluding self-performances leaves 60,368 and 24,696 cells. The 42 continuations added 504 checkpoints. We counted 758,982 generator and 759,300 discriminator updates in 759,300 attempted batches.

\clearpage
\section{Prior uses and differences across intakes}\label{b-extra}
After inspecting the main results, we held the recorded choices fixed and varied one side of the evaluation at a time. We restricted the source panel for the original singers, then used the original source panel for the new singers.

\subsection{A restricted set of performances}
Removing nine recordings previously used for training, calibration or evaluation left 21 recordings by 13 performers. Excluding four self-performances gave the same 2,012 of 2,016 possible pairs for every rule. We tracked prior use by catalog entry, so different masters of a work could escape this check.

\begin{supptab}
\caption{Validation results on the restricted 21 recordings. Each sign refers to one of the 96 target means. We retain zeros when two rules choose the same checkpoint.}\label{tab:b-history}
\setlength{\tabcolsep}{8pt}
\begin{tabular}{@{}llrrr@{}}\toprule
Rule difference & Outcome & Mean & 95\% interval & Higher / lower / tied\\\midrule
Full minus E200 & $Q$ & $+.0828$ & $[+.0667,+.0984]$ & 88 / 7 / 1\\
 & $P$ & $+.0556$ & $[+.0325,+.0807]$ & 65 / 30 / 1\\
 & $S$ & $+.0069$ & $[+.0021,+.0119]$ & 53 / 42 / 1\\\midrule
E500 minus E200 & $Q$ & $+.0074$ & $[-.0111,+.0265]$ & 47 / 49 / 0\\
 & $P$ & $+.0131$ & $[-.0077,+.0355]$ & 50 / 46 / 0\\
 & $S$ & $+.0065$ & $[+.0015,+.0116]$ & 52 / 44 / 0\\\midrule
Two stages minus wide & $Q$ & $+.0164$ & $[+.0050,+.0286]$ & 37 / 13 / 46\\
 & $P$ & $-.0027$ & $[-.0191,+.0130]$ & 24 / 26 / 46\\
 & $S$ & $-.0045$ & $[-.0084,-.0010]$ & 17 / 33 / 46\\\bottomrule
\end{tabular}
\end{supptab}

\subsection{Extending to new targets}
We recovered every recorded Full and E200-capped choice for the 42 additional singers from their eligible development recordings. Table~\ref{tab:extension} lists the five intakes in order. The 30 validation recordings by 17 performers supplied 1,240 pairs after self-exclusion. Thirty-three targets had 30 recordings, two had 29, three had 28 and four had 27. We report $Q$ and $S$ for all 42 singers and make no extension-wide estimate of $P$.

\begin{supptab}
\caption{Changes from E200 among the 42 additional targets. The capped rule uses ten development checkpoints. Full uses all 22.}\label{tab:b-42}
\setlength{\tabcolsep}{8pt}
\begin{tabular}{@{}llrrr@{}}\toprule
Rule & Outcome & Mean & 95\% interval & Higher / lower / tied\\\midrule
Full & $Q$ & $+.0729$ & $[+.0543,+.0933]$ & 36 / 2 / 4\\
 & $S$ & $+.0005$ & $[-.0058,+.0074]$ & 18 / 20 / 4\\\midrule
E500 & $Q$ & $-.0193$ & $[-.0411,+.0025]$ & 16 / 26 / 0\\
 & $S$ & $+.0014$ & $[-.0053,+.0083]$ & 21 / 21 / 0\\\midrule
Choose through E200 & $Q$ & $+.0568$ & $[+.0355,+.0791]$ & 30 / 5 / 7\\
 & $S$ & $-.0033$ & $[-.0101,+.0039]$ & 15 / 20 / 7\\\bottomrule
\end{tabular}
\end{supptab}

\paragraph{Intervals.}
Each table uses 20,000 percentile bootstrap draws conditional on the development choices and available trajectories. We drew source performers and targets independently, keeping each performer's recordings together. Target draws were stratified by the two original blocks for the restricted panel and the five intakes for the extension. We averaged eligible recordings within target and weighted target draws equally.

\clearpage
\section{Probes on held-out source performers}\label{b-replay}
\begin{suppfig}
\centering\includegraphics[width=.98\linewidth]{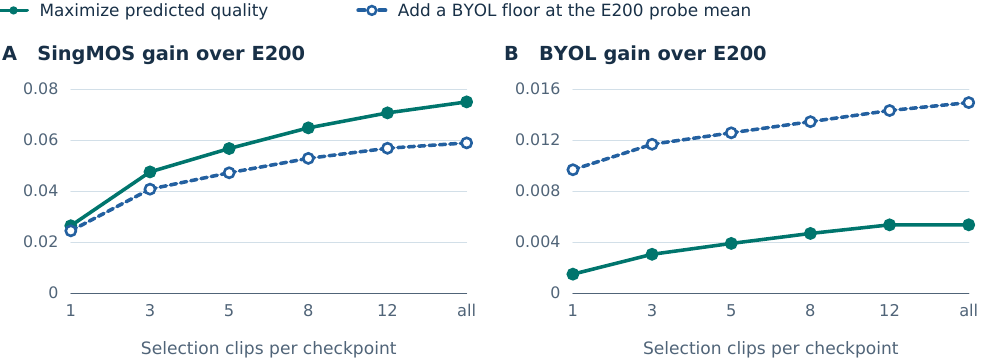}
\caption{Exploratory replay on the development grid, holding out one source singer at a time. Both curves use the same 22 epochs and recordings. The blue rule keeps only checkpoints whose mean BYOL on the probes reaches the E200 probe mean. The horizontal axis shows distinct selection budgets. The last point uses all eligible recordings in each fold.}
\label{fig:probe}
\end{suppfig}

\begin{supptab}\centering\small
\caption{Development replay for the original bank and the first four intakes at a fixed probe count. The two design columns report gains in $Q$ over E200. All differences are wider minus narrower. SD is the sample standard deviation of the per-singer quality differences. Both counts strict increases on both metrics.}
\label{tab:probes110}
\setlength{\tabcolsep}{3.7pt}
\begin{tabular}{@{}lrrrrrrrr@{}}\toprule
Group & $n$ & $10\times11$ & $22\times5$ & $\Delta Q$ & SD & $\Delta S$ & $Q$ up & Both\\\midrule
\multicolumn{9}{l}{\emph{Maximize predicted quality}}\\[2pt]
Original & 96 & $+.0488$ & $+.0569$ & $+.0081$ & 0.0369 & $+.0043$ & 47 & 29 \\
Intake 1 & 3 & $+.0145$ & $+.0224$ & $+.0079$ & 0.0402 & $+.0061$ & 1 & 1 \\
Intake 2 & 13 & $+.0527$ & $+.0472$ & $-.0055$ & 0.0146 & $+.0044$ & 6 & 4 \\
Intake 3 & 10 & $+.0740$ & $+.0671$ & $-.0069$ & 0.0243 & $+.0016$ & 3 & 2 \\
Intake 4 & 13 & $+.0237$ & $+.0267$ & $+.0029$ & 0.0427 & $+.0001$ & 5 & 3 \\
\midrule
\multicolumn{9}{l}{\emph{Require similarity at least as high as E200, then maximize quality}}\\[2pt]
Original & 96 & $+.0326$ & $+.0476$ & $+.0150$ & 0.0324 & $+.0034$ & 59 & 42 \\
Intake 1 & 3 & $+.0201$ & $+.0177$ & $-.0024$ & 0.0297 & $+.0021$ & 1 & 1 \\
Intake 2 & 13 & $+.0252$ & $+.0304$ & $+.0052$ & 0.0228 & $-.0006$ & 7 & 4 \\
Intake 3 & 10 & $+.0361$ & $+.0412$ & $+.0051$ & 0.0242 & $+.0004$ & 6 & 3 \\
Intake 4 & 13 & $+.0186$ & $+.0297$ & $+.0111$ & 0.0419 & $+.0039$ & 6 & 4 \\
\bottomrule\end{tabular}

\end{supptab}

For each held-out source, 14 to 19 development recordings were eligible. We enumerated 115,928,538 subsets across 1,785 nonempty folds and the two fixed-width schedules on 138 targets. Each subset was evaluated with and without the similarity floor. The analysis averages subsets within each fold, recordings within each recipient and finally recipients.

\clearpage
\section{Screening at a fixed budget}\label{b-screen}
\begin{supptab}\centering\small
\caption{Exploratory source-held-out replay within development. Columns
C, W and T report changes in predicted quality from E200 for $10\times11$,
$22\times5$ and two-stage screening. The last three columns compare T
with W. Up counts positive differences in expected quality across singers.
The first six rows maximize predicted quality. The final row applies the
similarity floor to all three designs on the original singers.}
\label{tab:screen-review}
\setlength{\tabcolsep}{4pt}
\begin{tabular}{@{}lrrrrrrr@{}}
\toprule
Group & $n$ & C & W & T & $\Delta Q$ & $\Delta S$ & Up \\
\midrule
Original & 96 & $+0.0488$ & $+0.0569$ & $+0.0677$ & $+0.0107$ & $+0.0014$ & 86 \\
Intake 1 & 3 & $+0.0145$ & $+0.0224$ & $+0.0275$ & $+0.0051$ & $-0.0001$ & 3 \\
Intake 2 & 13 & $+0.0527$ & $+0.0472$ & $+0.0563$ & $+0.0091$ & $+0.0011$ & 10 \\
Intake 3 & 10 & $+0.0740$ & $+0.0671$ & $+0.0766$ & $+0.0094$ & $+0.0019$ & 7 \\
Intake 4 & 13 & $+0.0237$ & $+0.0267$ & $+0.0311$ & $+0.0044$ & $+0.0004$ & 7 \\
Intake 5 & 3 & $+0.0137$ & $+0.0067$ & $+0.0121$ & $+0.0055$ & $-0.0011$ & 2 \\
\midrule
Original, floor & 96 & $+0.0326$ & $+0.0476$ & $+0.0509$ & $+0.0033$ & $+0.0005$ & 63 \\
\bottomrule
\end{tabular}
\end{supptab}

\begin{supptab}\centering\small
\caption{Fixed schedules relative to E200 on the 96 original singers. A star indicates the development similarity floor. Joint gains require strict increases in both $Q$ and $S$ at the stated unit. The final column counts individual target--recording pairs out of 2,876.}
\label{tab:fixed}
\setlength{\tabcolsep}{5pt}
\begin{tabular}{@{}lrrrrrr@{}}\toprule
Rule & $\Delta Q$ & $\Delta S$ & $Q$ up & $S$ down & Both up & Pairs up\\\midrule
C & $+0.0492$ & $-0.0005$ & 68 & 43 & 34 & 804 \\
W & $+0.0519$ & $+0.0084$ & 71 & 39 & 44 & 1,065 \\
T & $+0.0664$ & $+0.0042$ & 76 & 45 & 41 & 1,014 \\
C* & $+0.0263$ & $+0.0105$ & 44 & 7 & 40 & 808 \\
W* & $+0.0460$ & $+0.0153$ & 66 & 7 & 62 & 1,199 \\
T* & $+0.0454$ & $+0.0150$ & 60 & 4 & 58 & 1,174 \\
\bottomrule\end{tabular}
\end{supptab}

For $m$ eligible recordings, the number of two-stage schedules is $C(m,13)C(13,2)=C(m,2)C(m-2,11)$. Averaging over every opening pair in each 13-recording subset weights these schedules equally. In validation, coincident decisions among the six fixed rules reduced the 17,256 policy positions to 8,661 distinct outputs.

\subsection{The separate evaluation panel}

The nominal input durations were 3,900--4,000 seconds for C, 3,520 for W and 3,820--3,880 for T. All three spend 110 conversions per singer. We hold the input durations fixed in the opening-pair comparison in Section~\ref{b-open}.

\begin{supptab}\centering\small
\caption{Additional benefit of the full search. C uses 11 recordings on ten checkpoints through E200. The 95\% intervals resample targets and source performers. Ties are retained in all 96 target means.}
\label{tab:fullbudget}
\setlength{\tabcolsep}{3.9pt}
\begin{tabular}{@{}lrrr@{}}\toprule
Contrast & $\Delta Q$ [interval] & $\Delta P$ [interval] & $\Delta S$\\\midrule
Full minus E200 & $+0.0810$ $[0.0662,0.0969]$ & $+0.0549$ $[0.0342,0.0787]$ & $+0.0071$ \\
Full minus T & $+0.0146$ $[0.0071,0.0232]$ & $+0.0087$ $[-0.0018,0.0202]$ & $+0.0029$ \\
Full minus C & $+0.0319$ $[0.0200,0.0450]$ & $+0.0054$ $[-0.0118,0.0217]$ & $+0.0077$ \\
Full minus E500 & $+0.0737$ $[0.0586,0.0895]$ & $+0.0406$ $[0.0177,0.0656]$ & $-0.0003$ \\
\bottomrule\end{tabular}
\end{supptab}

\clearpage
\section{Uniformly drawn probe sets}\label{sec:subsets}
For each singer $t$ we enumerated all eligible sets of five recordings for W and eleven for C. For each epoch $e$, $w_{te}$ is the probability of selecting it under W minus the probability under C. $z_{te}$ is the singer's mean change on validation from E200 to $e$. $K_t$ contains epochs covered by the original validation panel or the fixed-order extension. We evaluate $\sum_{e\in K_t}w_{te}z_{te}$ directly.

We drew two epochs per target independently with replacement before collecting new scores. For epochs outside the original validation data, the draw probability $p_{te}$ was proportional to the larger absolute weight across the unconstrained and constrained policies. The draws remained fixed when the fixed-order extension added coverage. For each policy the estimate is

\[\widehat D_t=\sum_{e\in K_t}w_{te}z_{te}+\tfrac{1}{2}\sum_{j=1}^{2}\mathbf{1}\{e_{tj}\notin K_t\}\,\frac{w_{t,e_{tj}}z_{t,e_{tj}}}{p_{t,e_{tj}}}.\]

The 192 draws corresponded to 170 distinct target--epoch choices and 5,092 target--recording pairs. The fixed-order evaluation supplied 1,290 of these outcomes. We obtained the other 3,802 separately. Repeated draws retain their multiplicity. With $a_{tj}$ denoting the summand before multiplication by one half, the estimated variance of the 96-singer mean is $\sum_t(a_{t1}-a_{t2})^2/(4\cdot96^2)$.

\begin{supptab}\centering\small
\caption{Expected W minus C on the validation panel. Parentheses give Monte Carlo standard errors due to the two draws per target, conditional on the fixed data.}
\label{tab:mc}
\begin{tabular}{@{}lrr@{}}\toprule
Selection rule & $\Delta Q$ (MC SE) & $\Delta S$ (MC SE)\\\midrule
Quality only & $+0.0095$ (0.0019) & $+0.0059$ (0.0008) \\
Similarity floor & $+0.0203$ (0.0025) & $+0.0058$ (0.0007) \\
\bottomrule\end{tabular}
\end{supptab}

The standard errors quantify Monte Carlo uncertainty from sampling missing epochs for W and C. With only the original validation outcomes treated as known, estimated changes in $Q$ were $+0.0100$ and $+0.0191$. The fixed order gave $+0.0027$ and $+0.0197$, respectively. A randomized two-stage rule would also require averaging over the opening screen and its finalists.

\clearpage
\section{Rankings after checkpoint selection}\label{b-after}
\begin{suppfig}\centering
\includegraphics[width=0.73\linewidth]{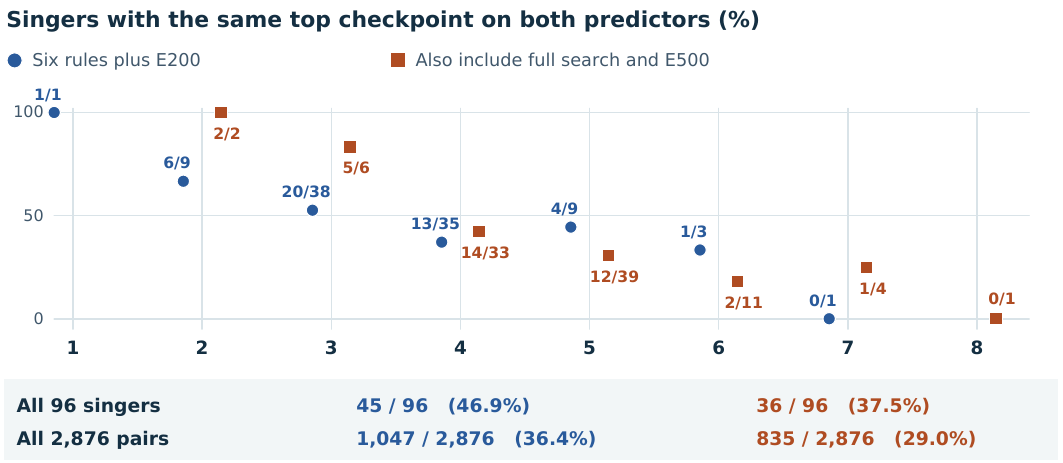}
\caption{When do the quality predictors rank the same epoch first? The horizontal axis counts distinct candidates. Height gives the percentage of targets with the same winner on both predictors. Fractions give exact counts. A missing marker means no targets in that group. The bottom rows compare complete sets, first on target means and then separately by target and recording.}
\label{fig:top}
\end{suppfig}

After fixing all development choices, we asked how often the two quality predictors ranked the same epoch first on validation. We counted an epoch only once per singer, even when several rules chose it.

\begin{supptab}
\caption{Validation rankings among distinct available epochs. The first set contains E200 and the epochs chosen by the six 110-probe schedules. The second adds E500 and Full. The final two columns give median differences among singers with distinct winners.}
\label{tab:validation-choice}
\setlength{\tabcolsep}{7pt}
\begin{tabular}{@{}lrrrrr@{}}\toprule
Candidate set & Singer--epochs & Same best & Different & $Q(e_Q)-Q(e_P)$ & $P(e_P)-P(e_Q)$\\\midrule
First & 343 & 45 & 51 & .0569 & .0589\\
Second & 451 & 36 & 60 & .0696 & .0690\\\bottomrule
\end{tabular}
\end{supptab}

Here $e_Q$ and $e_P$ denote the validation winners on the two predictor scales. One singer had only one candidate in the first set. At the level of individual conversions, the predictors agreed on the winner for 1,047 of 2,876 pairs in the first set and 835 in the second.

\paragraph{Holding out a source performer.}
On the original development grid the gain in expected $Q$ for screening over wide search was 0.0107 $[0.0083,0.0132]$. The interval resamples recipients within blocks and source singers independently with fold expectations fixed. Twelve recipients gained more than 0.02 points. Forty-nine had higher expected $Q$ under screening than under both fixed schedules. The similarity constraint reduced the gain over W to 0.0033 and yielded a negative mean difference in two of the first four intakes.

\paragraph{Extension groups.}
Allowing epochs above 200 added 0.0291, 0.0156, 0.0125, 0.0184 and 0.0059 in mean $Q$ for Intakes 1--5, respectively. Omitting any one validation performer left the gains of Full over E200 positive. In Intake 2 the similarity floor raised the count gaining on both $Q$ and $S$ from 8 to 12, with $+0.0607$ in mean $Q$ over E200. In Intake 3 the count stayed at four and the $Q$ gain fell from 0.0969 to 0.0350. In Intake 4 four recipients kept E200, contributing exact zeros. The three later arrivals gained 0.0177, 0.0239 and 0.0779 on $Q$. Their $S$ differences were $+0.0038$, $-0.0333$ and $-0.0172$, respectively.

\paragraph{Expanding the candidate set.}
When we added Cap, Floor and the shared E450 to the second set in Table~\ref{tab:validation-choice}, the twelve rules yielded 547 distinct singer--epoch combinations.

Agreement fell from 36 singers to 32 and from 835 pairs to 714. Section~\ref{b-complete} describes score coverage.

\paragraph{Two-epoch assignment.}
Table~\ref{tab:binaryP} compares the development choice with E200 and with a reshuffling of the same number of late choices. The agreement counts in Table~\ref{m:assign} refer to each singer's validation winner.

\clearpage
\section{Changing the two opening performances}\label{b-opening-order}\label{b-open}
\subsection{The fixed order}
After removing each recipient's own performances, we filled the first five slots by giving priority to languages yet to appear. Within that priority, and throughout the remaining slots, we preferred a new source performer, then the less frequent language, then the lower SHA-256 digest of \texttt{MB-SVC-probe-v1|} followed by the printed recording code. We updated the priorities after each selection.

\begin{supptab}
\caption{Every distinct 13-recording prefix used in validation. The first five entries, common to all singers, are Q43, Q09, Q12, Q25 and Q45. The table gives the remaining eight entries.}\label{tab:b-order}
\setlength{\tabcolsep}{6pt}
\begin{tabular}{@{}lrrrrrrrrr@{}}\toprule
Recipients & 6 & 7 & 8 & 9 & 10 & 11 & 12 & 13 & $n$\\\midrule
All others & Q11 & Q14 & Q3 & Q05 & Q2 & Q10 & Q34 & Q1 & 92\\
N33 & Q11 & Q3 & Q05 & Q2 & Q10 & Q34 & Q1 & Q18 & 1\\
N69 & Q11 & Q14 & Q2 & Q05 & Q34 & Q10 & Q1 & Q18 & 1\\
N74 & Q11 & Q14 & Q3 & Q05 & Q34 & Q10 & Q1 & Q18 & 1\\
N75 & Q11 & Q14 & Q3 & Q05 & Q2 & Q10 & Q34 & Q18 & 1\\\bottomrule
\end{tabular}
\end{supptab}

We ranked epochs by mean $Q$, resolving ties by higher mean $S$ and then earlier epoch. W uses the first five recordings and C the first eleven on the first ten checkpoints. T tests all 22 on the first two recordings and ranks the six finalists on all thirteen. With the similarity floor, T reserves a place for E200, takes the other five from the initial ranking and applies the floor on the final thirteen. We reconstructed every decision, including the three substitutions, before joining validation results.

\subsection{Coverage of the alternative choices}
Each substitution preserved the final thirteen recordings and total processed seconds. Of 288 decisions, 193 returned the original checkpoint and hence a difference of zero. Of the 95 switches, 71 led to checkpoints with complete scores on that singer's eligible validation inputs under one of the six schedules, E200, E500 or Full. We paired the two choices on the same inputs for these switches.

\begin{supptab}
\caption{Alternative opening pair minus Q43 and Q09. The fraction gives covered switches out of all switches. The last six columns describe covered switches only. The 10th percentile uses linear interpolation between ordered recipient means.}\label{tab:b-alts}
\setlength{\tabcolsep}{5.2pt}
\begin{tabular}{@{}lrrr rr rr@{}}\toprule
& &\multicolumn{2}{c}{$\Delta Q$}&\multicolumn{2}{c}{$\Delta P$}&\multicolumn{2}{c}{$\Delta S$}\\
\cmidrule(lr){3-4}\cmidrule(lr){5-6}\cmidrule(lr){7-8}
Opening & Scored & Mean & 10th & Mean & 10th & Mean & 10th\\\midrule
Q43, Q12 & 21/28 & $+.0221$ & $-.0569$ & $+.0322$ & $-.0897$ & $+.0175$ & $-.0126$\\
Q09, Q45 & 25/32 & $+.0030$ & $-.0840$ & $+.0213$ & $-.1065$ & $+.0156$ & $-.0062$\\
Q12, Q45 & 25/35 & $+.0156$ & $-.0358$ & $+.0379$ & $-.0637$ & $+.0153$ & $-.0095$\\\bottomrule
\end{tabular}
\end{supptab}

\paragraph{Coverage and stability.}
The 24 unobserved switches involved checkpoints that no other rule selected. The positive means in Table~\ref{tab:b-alts} therefore apply only to covered switches. They may overstate or understate the gain from changing the opening pair.

The stability count includes every development decision, even when a singer switched in several trials. The six schedules shared the conversions counted in Section~\ref{b-screen}.

\clearpage
\section{Matching the duration of trial conversions}\label{b-seconds}
At the same conversion count, T processed 300--360 seconds more audio than W in the fixed order. We matched both quantities in a post hoc replay of the unconstrained rule on the complete development grid, leaving the validation decisions unchanged.

\subsection{Paired schedules}
For each target we held out all recordings by one source performer. From the remaining recordings we chose two openers, a disjoint set of eleven and a triple from those eleven. T scores the opening pair on 22 checkpoints, then all eleven additional recordings on its six finalists. W scores the same opening pair and the triple on all 22 checkpoints. T ranks its finalists on all thirteen. Write $a$, $b$ and $c$ for the sums of seconds in the pair, the eleven and the triple. Both schedules use 110 conversions. To match seconds we require
\[
22a+6b=22(a+c),\qquad 3b=11c.
\]
On the observed 20-, 30- and 40-second grid, the only feasible sums are $b=330$ and $c=90$. We enumerated 7,334,500 eligible choices of the opening pair and eleven further recordings across folds. Within a fold, we weighted each choice equally. Conditional on the eleven-set, we averaged W over every admissible triple. The matched totals were 3,300, 3,520 or 3,740 seconds. Audio duration is measured before conversion. Inference speed and data movement may vary between models.

\begin{suppfig}
\centering\includegraphics[width=.99\linewidth]{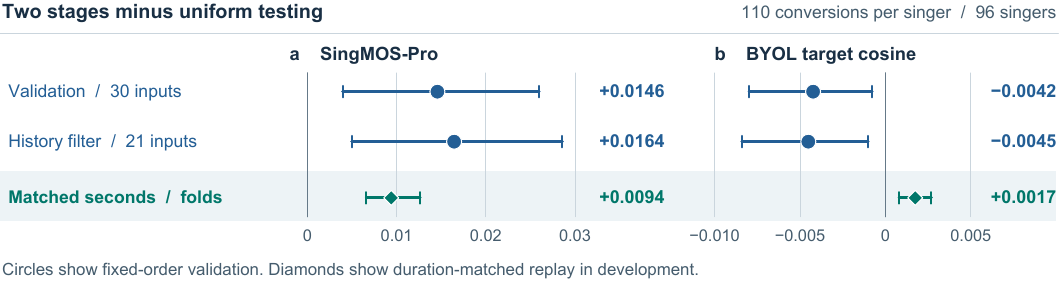}
\caption{T minus W. The two upper rows compare fixed orders on the original validation panel and its restricted subset. The lower row averages over duration-matched schedules within development. Bars show descriptive 95\% intervals. The samples overlap.}\label{fig:b-replay}
\end{suppfig}

\begin{supptab}
\caption{Paired effects after matching both resources in development. Higher and lower counts compare expected held-out scores averaged within each target. Development provides both outcomes shown here.}\label{tab:b-time}
\setlength{\tabcolsep}{10pt}
\begin{tabular}{@{}lrrr@{}}\toprule
Outcome & T minus W & 95\% interval & Higher / lower\\\midrule
SingMOS-Pro & $+.0094$ & $[+.0066,+.0126]$ & 76 / 20\\
BYOL cosine & $+.0017$ & $[+.0008,+.0027]$ & 62 / 34\\\bottomrule
\end{tabular}
\end{supptab}

\paragraph{Coverage and interpretation.}
There were 1,244 target--performer folds after self-exclusions. Of these, 1,049 admitted an exact match. We omitted 195 folds with no suitable set of eleven. Two performers accounted for 192 of these omissions. The matched folds cover all 96 targets, 14 recordings by 11 performers and 1,334 target--recording pairs. We averaged schedule expectations over eligible held-out recordings within target, then weighted the 96 targets equally.

We used 20,000 crossed draws for the figure and table, resampling targets within blocks independently of source performers and holding fold expectations fixed. We used the same number of draws for the full validation row. T gained on $Q$ in both validation and replay, whereas the sign of the $S$ difference changed. Because the replay changed recordings and averaged over orders, it leaves the effect of duration alone unresolved.

\clearpage
\section{Transfer from a retained checkpoint}\label{b-donors}
\begin{supptab}\centering\small
\caption{Changing donor epoch under fixed 30-second support. The unit column counts donors or recipients. Q denotes SingMOS and S denotes BYOL.}
\label{tab:donor-epoch}
\setlength{\tabcolsep}{4.5pt}
\begin{tabular}{lrrrrr}\toprule
Contrast & Units & $\Delta$Q & Q up & $\Delta$S & S up \\\midrule
Donors, Pick vs E200 & 12 & $+0.0298$ & 9 & $+0.0057$ & 7 \\
Donors, E500 vs E200 & 12 & $+0.0129$ & 8 & $-0.0009$ & 7 \\
Donors, Pick vs E500 & 12 & $+0.0168$ & 9 & $+0.0066$ & 8 \\
Recipients, Pick vs E200 & 96 & $+0.0318$ & 65 & $+0.0046$ & 60 \\
Recipients, E500 vs E200 & 96 & $+0.0149$ & 55 & $+0.0008$ & 50 \\
Recipients, Pick vs E500 & 96 & $+0.0169$ & 60 & $+0.0038$ & 50 \\
\bottomrule\end{tabular}\end{supptab}

Eleven donors served 77 recipients. M001, trained separately from the 138 singers in the bank, served 19. Its selected checkpoint was E350. All 12 donors contribute to the main estimates. To test sensitivity to donor concentration, we excluded M001 and then left out each remaining donor in turn.

\begin{suppfig}\centering
\includegraphics[width=.985\linewidth]{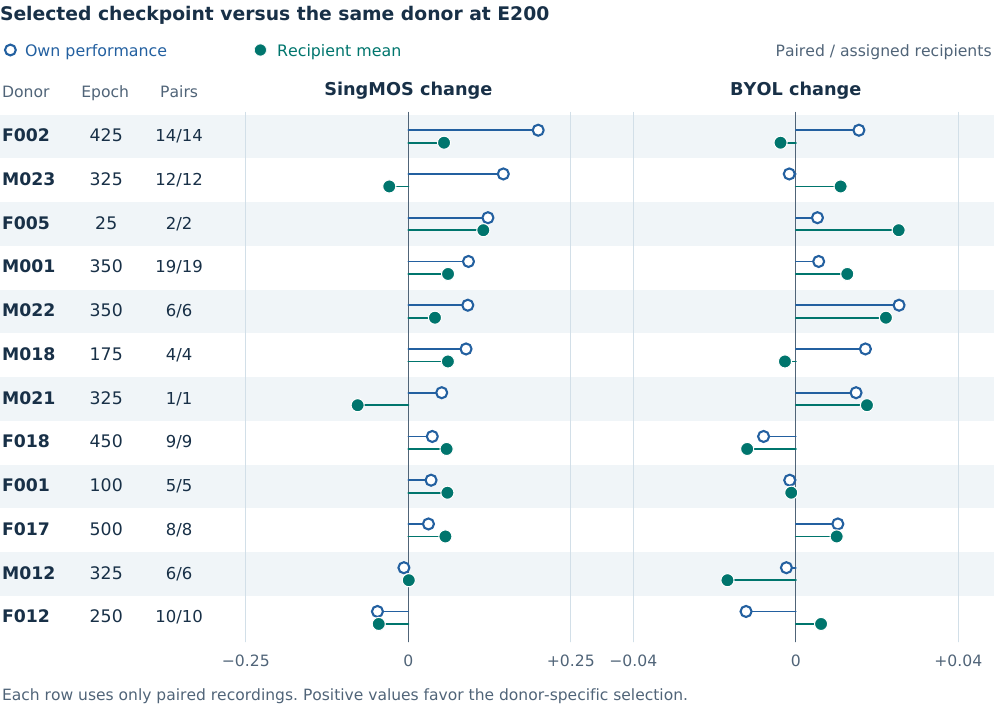}
\caption{Changes on the same performances for 12 donors and 96 paired recipients. Each open circle refers to direct use. The filled circle averages changes among observed recipients after 20 epochs of adaptation on 30 seconds of material. Each donor appears once, even if many recipients used it.}
\label{fig:reuse}
\end{suppfig}

\clearpage
\section{Support, checkpoints and identity references}\label{app:dosemethods}
\begingroup\small\setlength{\parskip}{1.5pt}
\paragraph{Support sets.}
Each target has a pool of previously separated vocal stems. The material pipeline divides available excerpts into non-overlapping 2.5-second windows. It retains windows with finite waveform and feature values, waveform RMS of at least 0.001, at most 1\% of samples with absolute amplitude at or above 1, and a pre-interpolation RMVPE voiced fraction of at least 0.5 \cite{wei}. For each repeat, the selection cycles across works and stratifies each work's windows by median fundamental frequency. A seeded order determines which windows enter the support prefix. The eight sets contain \(30,60,120,180,300,450,600,\) or \(900\) seconds of accepted windows. Within a repeat, the smaller sets are strict prefixes of the same selection. Duration describes the sum of selected windows, including their internal unvoiced regions. The bucket sampler may repeat exposures when filling batches.

\paragraph{Training and checkpoints.}
We use the F0-conditioned, 48-kHz RVC v2 configuration with FP32 training and a batch size of eight. Each support set starts from the same donor weights for that target and uses fresh AdamW optimizers for the generator and discriminator. The same three seeds (831101, 831102, and 831103) jointly vary excerpt selection and training randomness. Each duration within a repeat has its own trajectory. The six checkpoints at epochs \(1,3,5,10,15,\) and \(20\) lie along that trajectory. For the next update after \(u\) successful generator--discriminator update pairs, the learning rate follows {\normalsize\(\eta_0\gamma^{u/B_{180}}\)}, with {\normalsize $\eta_0=10^{-4}$, $\gamma=0.999875$, AdamW $\beta=(0.8,0.99)$ and $\epsilon=10^{-9}$}. Here \(B_{180}\) is the realized sampler batch count per epoch for the 180-second condition in the same target and repeat. We define the realized training budget at a checkpoint by its successful update-pair count.

\paragraph{Queries and identity references.}
The primary query set consists of two fixed 40-second external English-language singing excerpts, denoted P1 and P2. A separate 20-second query from each target supplies a self-reconstruction context. The primary contrasts use only external queries, where the source and target singers differ. We score target similarity against a fixed 20-second reference (R2) held out from the current adaptation support and self-query by work identifier. For 14 targets, the procedure reserves the shortest eligible work from the target's historical native training pool, breaking ties by work identifier. It tests 20-second windows at offsets of 30, 60, and 90 seconds in order and uses the first to pass source-only signal checks. All 14 selected windows began at 30 seconds. The other two references reuse earlier native-training holdouts with the same 30--50-second interval. The separation audit uses recording metadata and work identifiers.

\paragraph{Inference.}
We convert the fixed dry source vocals with RMVPE pitch extraction, zero semitone shift, index rate 0, speaker ID 0, protection 0.33, RMS-mix rate 1, and seed 831001. Inference uses FP32 with CUDA graphs disabled. The saved conversion is the 48-kHz mono PCM16 dry output. Metric computation uses the stored gain with the scorer's required input resampling.

\paragraph{Evaluation.}
The grid's primary quality outcome is the SingMOS-Pro overall prediction \cite{tang2026singmospro}. We resample to 16 kHz, apply the locked predictor to non-overlapping 10-second windows (including any shorter final window without padding), and weight predictions by window duration. The grid's primary similarity outcome is cosine similarity between the conversion and R2 in the space of the singer-identity BYOL encoder \cite{torres}. We resample to 44.1 kHz, embed non-overlapping four-second windows, and discard windows below the fixed RMS floor of 0.001. We normalize each embedding, form a duration-weighted centroid, and normalize that centroid before taking the cosine. The scoring export also preserves pitch agreement and an auxiliary ECAPA identity measure \cite{ecapa} for diagnostics. Energy-based exclusions remain missing in the auxiliary record.

\paragraph{Accounting.}
The 384 training trajectories (\(16 \times 8 \times 3\)) yielded 2,304 checkpoints. The 6,912 evaluations comprise 4,608 conversions of the two external performances and 2,304 self-reconstructions. Adding 48 unadapted donor baselines gives 6,960 scoring contexts, all with finite scores on both primary outcomes. Several baseline contexts pair one waveform with different target references. The exports count each target once, including the 14 original targets and two whose runs we recovered.

\par\endgroup

\clearpage
\section{Averaging over support, seed and performance}\label{sec:duration}
We compared the eight nested sets at equal epochs and separately at equal update counts.

D01--D16 form two groups of eight singers from the original bank. Each group used one fixed E200 donor throughout the grid. We excluded the exploratory four-singer study.

Each target contributes both performances, P1 and P2, under all three joint draws of support and training seed (\appsec{app:dosemethods}).

\subsection{Target-level analysis}
\label{sec:analysis}

For outcome \(m\), let \(Y_{im}(d,e,r,q)\) be the score for target \(i\), support duration \(d\), epoch \(e\), joint repeat \(r\), and external query \(q\). Equally weighted target estimates follow from matched score differences for recipe \(b=(d_b,e_b)\) versus \(a=(d_a,e_a)\).
\begin{equation}
  D_{im}(b,a)=\frac{1}{3}\sum_{r=1}^{3}\frac{1}{2}\sum_{q=1}^{2}
  [Y_{im}(d_b,e_b,r,q)-Y_{im}(d_a,e_a,r,q)],\qquad
  \overline{D}_m=\frac{1}{16}\sum_{i=1}^{16}D_{im}.
\end{equation}
The target is the resampling unit because each singer contributes multiple checkpoints, queries and repeats. We report mean changes, counts by direction and pointwise percentile intervals from 20,000 target bootstrap draws \cite{efron1979}, conditional on the two donors and queries.

We also tested the direction of the individual changes with a post hoc two-sided exact sign test, dropping ties with absolute differences at most \(10^{-12}\). For each metric we tested six 900-minus-30-second contrasts at fixed epochs and eight E20-minus-E1 contrasts at fixed durations. We applied the Holm adjustment jointly across the 28 tests \cite{holm1979}.

\paragraph{Matched-update sensitivity analysis.}
When several durations reached the same update count $U$ within a target and repeat, we compared the longest and shortest available. We averaged first over both inputs, then over available repeats and finally over targets. Only $U=30$ and $U=60$ covered all targets, and the durations varied across runs. Section~\ref{b-equal} reports the separate experiment that fixes the comparison at 30 versus 900 seconds.

\subsection{Endpoint differences}
\label{sec:results}

At E20 the 900-second models scored 0.15946 below the 30-second models on mean $Q$. All 16 differences were negative. Their magnitudes ranged from 0.00035 to about 0.54 (Fig.~\ref{fig:targets}, Table~\ref{tab:targets}).

At 30 seconds, $Q$ fell by 0.19043 between E1 and E20 while $S$ rose by 0.04238. The pointwise interval for the mean increase in $S$ excluded zero, whereas the adjusted sign test for 14 increases in 16 targets gave $p=0.07108$.

\begin{supptab}
\centering
\small
\caption{External-query endpoint contrasts across 16 targets. Intervals are pointwise percentile intervals for equal-target mean differences. Increase/decrease counts and Holm-adjusted exact sign tests refer to target-level directions.}
\label{tab:dosemain}
\begin{tabular}{@{}llrrcc@{}}
\toprule
Contrast & Outcome & Mean & 95\% interval & Inc./dec. & Holm \(p\) \\
\midrule
900 s minus 30 s at E20 & SingMOS & \(-0.1595\) & \([-0.2315,-0.0970]\) & \(0/16\) & 0.00085 \\
 & BYOL & \(-0.0016\) & \([-0.0263,+0.0243]\) & \(8/8\) & 1.00000 \\
E20 minus E1 with 30 s & SingMOS & \(-0.1904\) & \([-0.2482,-0.1406]\) & \(0/16\) & 0.00085 \\
 & BYOL & \(+0.0424\) & \([+0.0156,+0.0780]\) & \(14/2\) & 0.07108 \\
\bottomrule
\end{tabular}
\end{supptab}

\clearpage
\section{Duration effects by recipient}\label{b-by-voice}
\begin{suppfig}
\centering
\includegraphics[width=0.79\linewidth]{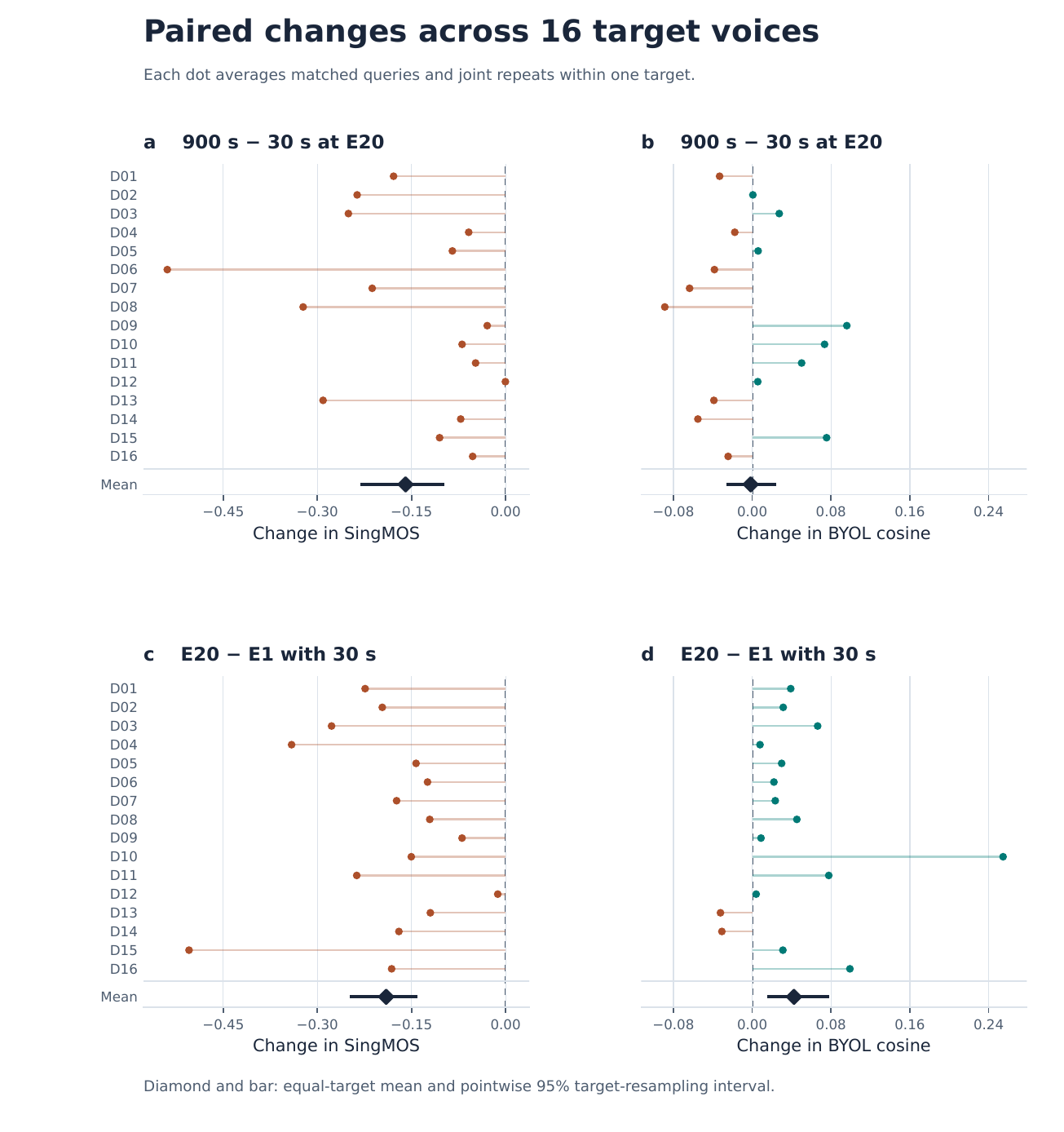}
\caption{Per-target paired differences. The upper row compares support duration at epoch 20, and the lower row compares epochs at 30 seconds. Each colored line connects a target mean to zero. The bottom diamond and bar of each panel represent the equal-target mean and its pointwise 95\% interval. Target labels are consistent across panels and Table~\ref{tab:targets}.}
\label{fig:targets}
\end{suppfig}

D15 lacked an ECAPA score. In a post hoc comparison on the other 15 singers, extending training from E1 to E20 on 30 seconds raised mean ECAPA by 0.0841. Both identity measures rose for 13 of 15, while predicted quality fell for all 15. Changing support at E20 gave a different pattern. With 900 rather than 30 seconds, mean ECAPA rose by 0.0524 and BYOL fell by 0.0067 in the same singers. Seven gained on both measures.

\subsection{Duration contrasts along the training trajectory}\label{app:doseinteraction}
The mean SingMOS difference between 900 and 30 seconds narrowed from \(-0.333\) at E5 to \(-0.159\) at E20. The change in the gap was \(+0.174\) \([+0.101,+0.245]\) for SingMOS and \(-0.013\) \([-0.041,+0.013]\) for BYOL. These pointwise intervals refer to a contrast chosen after we inspected the grid.

\clearpage
\section{Duration and epoch contrasts on D01--D16}\label{app:gridtargets}
Table~\ref{tab:targets} gives the paired changes plotted in Fig.~\ref{fig:targets}. Its last two columns separate the two performances so that changes of opposite sign within a singer remain visible. The coded data retain each training condition and query.

\begin{supptab}
\centering
\small
\setlength{\tabcolsep}{6pt}
\caption{All 16 targets. The first four numerical columns average both queries and all three repeats. The last two columns retain one query each, averaged across repeats, for SingMOS at fixed E20. BYOL columns are changes in cosine similarity.}
\label{tab:targets}
\begin{tabular}{@{}lrrrrrr@{}}
\toprule
 & \multicolumn{2}{c}{900 s minus 30 s at E20} & \multicolumn{2}{c}{E20 minus E1 with 30 s} & \multicolumn{2}{c}{E20 duration, SingMOS} \\
\cmidrule(lr){2-3}\cmidrule(lr){4-5}\cmidrule(l){6-7}
Target & SingMOS & BYOL & SingMOS & BYOL & P1 & P2 \\
\midrule
D01 & \(-0.1786\) & \(-0.0331\) & \(-0.2239\) & \(+0.0391\) & \(-0.1346\) & \(-0.2226\) \\
D02 & \(-0.2367\) & \(+0.0007\) & \(-0.1966\) & \(+0.0315\) & \(-0.3681\) & \(-0.1052\) \\
D03 & \(-0.2506\) & \(+0.0274\) & \(-0.2774\) & \(+0.0664\) & \(-0.3082\) & \(-0.1929\) \\
D04 & \(-0.0588\) & \(-0.0177\) & \(-0.3411\) & \(+0.0079\) & \(+0.0157\) & \(-0.1334\) \\
D05 & \(-0.0849\) & \(+0.0060\) & \(-0.1428\) & \(+0.0299\) & \(-0.0701\) & \(-0.0996\) \\
D06 & \(-0.5392\) & \(-0.0384\) & \(-0.1244\) & \(+0.0220\) & \(-0.5113\) & \(-0.5672\) \\
D07 & \(-0.2127\) & \(-0.0636\) & \(-0.1737\) & \(+0.0234\) & \(-0.1433\) & \(-0.2820\) \\
D08 & \(-0.3227\) & \(-0.0887\) & \(-0.1209\) & \(+0.0453\) & \(-0.4277\) & \(-0.2177\) \\
D09 & \(-0.0293\) & \(+0.0960\) & \(-0.0694\) & \(+0.0089\) & \(-0.0871\) & \(+0.0285\) \\
D10 & \(-0.0694\) & \(+0.0734\) & \(-0.1503\) & \(+0.2546\) & \(-0.0999\) & \(-0.0389\) \\
D11 & \(-0.0478\) & \(+0.0502\) & \(-0.2373\) & \(+0.0777\) & \(+0.0889\) & \(-0.1846\) \\
D12 & \(-0.0003\) & \(+0.0057\) & \(-0.0125\) & \(+0.0040\) & \(-0.0031\) & \(+0.0024\) \\
D13 & \(-0.2910\) & \(-0.0389\) & \(-0.1200\) & \(-0.0322\) & \(-0.3466\) & \(-0.2353\) \\
D14 & \(-0.0716\) & \(-0.0551\) & \(-0.1701\) & \(-0.0308\) & \(+0.1134\) & \(-0.2565\) \\
D15 & \(-0.1052\) & \(+0.0755\) & \(-0.5046\) & \(+0.0311\) & \(-0.0272\) & \(-0.1832\) \\
D16 & \(-0.0525\) & \(-0.0245\) & \(-0.1817\) & \(+0.0992\) & \(+0.0485\) & \(-0.1536\) \\
\bottomrule
\end{tabular}

\end{supptab}

\paragraph{Two training clocks.}
A 30-second run can complete twenty epochs before a 900-second run completes one. The duration grid scales learning-rate decay to the 180-second sampler length for each singer and repeat. The donor-epoch experiment uses the 30-second batch count and different source performances. We compare arms within each protocol.

\paragraph{References.}
The 20-second reference was separate from the adaptation set but came from an earlier native training pool for 14 singers. For those singers the native scores provide a benchmark on a previously used work.

\clearpage
\section{The first epochs in update time}\label{b-clock}
The unadapted baseline uses one conversion for each donor and external performance. The four distinct waveforms yield 32 scoring contexts because each recipient has a different reference. The 16 additional self-reconstructions do not enter these curves.

\begin{suppfig}\centering
\includegraphics[width=.99\linewidth]{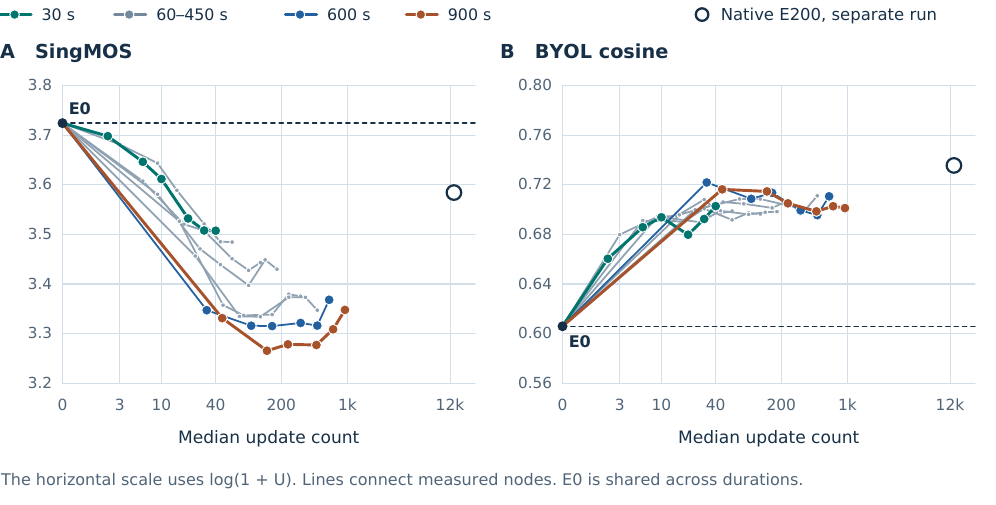}
\caption{Absolute scores in the 16-target grid. Points give equal-target means on the two external recordings. The horizontal position is the median realized update count for a recipe. Each duration starts at the same unadapted donor. Intermediate durations appear in gray. Lines connect observed checkpoints. The open circle is a separate native model. Its horizontal position uses attempted batches on the native training clock.}
\label{fig:step-axis}
\end{suppfig}

\begin{supptab}\centering
\caption{Checkpoints along the trajectory. U is the median number of successful generator and discriminator update pairs. For the separate native model, the counter is the median number of attempted batches. The count includes skipped updates.}
\label{tab:upoints}
\small\setlength{\tabcolsep}{10pt}
\begin{tabular}{@{}lrrrr@{}}\toprule
Support & Epoch & U & SingMOS & BYOL \\\midrule
Donor & 0 & 0 & 3.7240 & 0.6060 \\
30 s & 1 & 2 & 3.6978 & 0.6604 \\
30 s & 20 & 40 & 3.5074 & 0.7028 \\
600 s & 1 & 32 & 3.3473 & 0.7218 \\
600 s & 5 & 160 & 3.3153 & 0.7135 \\
600 s & 20 & 640 & 3.3682 & 0.7107 \\
900 s & 1 & 47 & 3.3313 & 0.7163 \\
900 s & 3 & 141 & 3.2656 & 0.7146 \\
900 s & 20 & 940 & 3.3479 & 0.7012 \\
Native & 200 & 13,200 & 3.5842 & 0.7355 \\
\bottomrule\end{tabular}
\end{supptab}

The first epoch takes two to four updates with 30 seconds of support and roughly 47 with 900 seconds. In the longer condition $Q$ fell from 3.3313 at E1 to 3.2656 at E3, then rose to 3.3479 at E20. We chose E3 for comparison after observing this minimum. From E3 to E20, 14 singers gained and the mean increase was $+0.0823$ $[0.0420,0.1210]$.

\paragraph{Initial optimization.}
Both networks inherit donor weights and start with fresh AdamW moments and no warmup. Apart from decay, the first bias-corrected step has magnitude $\eta_1 |g_1|/(|g_1|+\epsilon)$, close to the learning rate wherever $|g_1|$ is large relative to $\epsilon$. We tested whether a gradual start altered the early drop in $Q$ (Section~\ref{b-warmup}).

\clearpage
\section{Matching the optimization budget}\label{b-equal}
At E20 the median number of successful update pairs rose from 40 with 30 seconds of support (range 40--80) to 940 with 900 seconds (range 920--960). To separate duration from update count we first matched existing checkpoints as described in Section~\ref{sec:analysis}. We found matches for 41 of the 48 possible target--repeat pairs at \(U=30\) and 36 at \(U=60\). Both comparisons covered every target, with one to three paired repeats each.

Moving from the shorter to the longer available support changed the equal-target means by \(-0.0044\) in SingMOS and \(+0.0068\) in BYOL cosine at \(U=30\), and by \(-0.0342\) and \(-0.0123\) at \(U=60\). All four pointwise intervals included zero (Fig.~\ref{fig:matched}). The matching left frame exposure and elapsed time free to vary.

\begin{suppfig}
\centering
\includegraphics[width=0.84\linewidth]{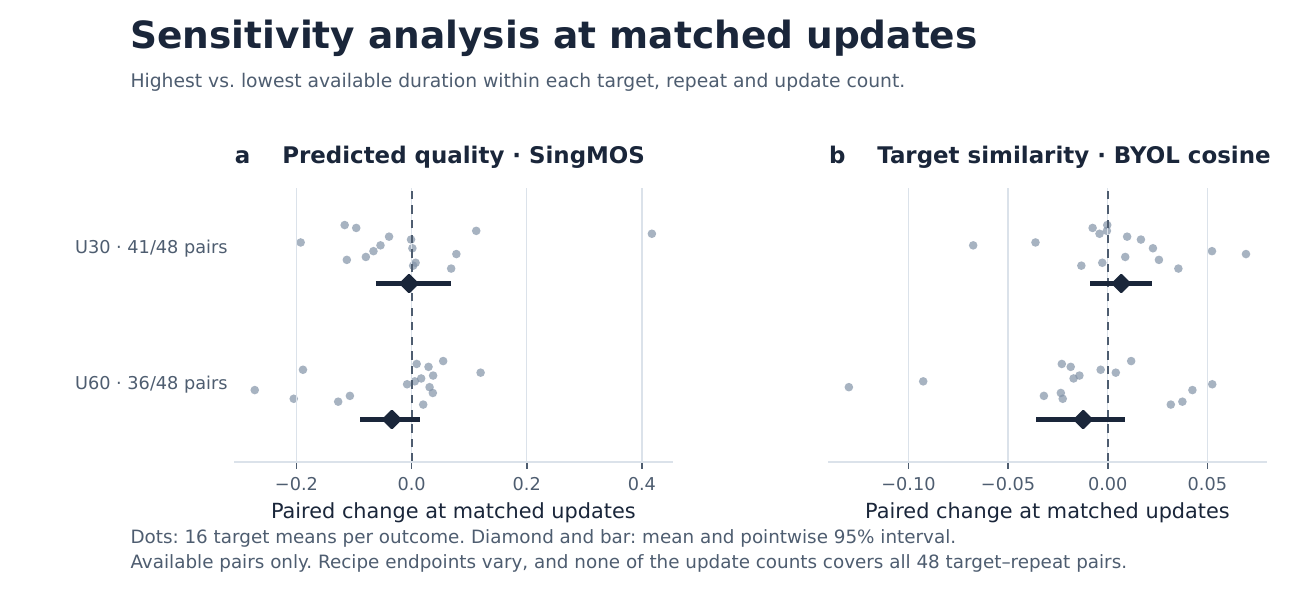}
\caption{Sensitivity analysis using available checkpoints after 30 or 60 successful generator--discriminator update pairs. Each point represents a target mean over its available repeats. Rows report matched target--repeat counts out of 48, with all 16 targets represented in each row. Diamonds and bars denote equal-target means and their pointwise 95\% intervals.}
\label{fig:matched}
\end{suppfig}

\paragraph{Coverage of the saved checkpoints.}
None of the matches included 900 seconds. At U30 all 41 target--seed pairs compared 30 seconds with 60, 120, 180 or 600 seconds (1, 24, 11 and 5 pairs). At U60, 35 of 36 compared 60 with 120 seconds and one compared 30 with 60. The 900 s/E1 versus 30 s/E20 contrast was $-0.1761$ SingMOS $[-0.2363,-0.1172]$ at different median update counts (47 and 40).

\paragraph{Comparing the two support extremes at fixed updates.}
We recovered 288 checkpoints at 10, 25 and 40 updates for 16 singers, three seeds and the two extreme durations. We reused 180 scores at coincident epochs and evaluated 396 new outputs. Each comparison shares a seed, learning-rate clock and query. U40 falls within the first pass over 900 seconds (46--48 batches), but covers 10--20 passes over 30 seconds.
\begin{supptab}\centering
\caption{900 s minus 30 s at identical updates. Q is predicted quality and S is BYOL cosine. S up counts the singers with higher BYOL on 900 s. Intervals resample singers within sex blocks.}
\label{tab:steps}
\small\setlength{\tabcolsep}{4pt}
\begin{tabular}{@{}rrrrrrr@{}}\toprule
U & 30 s Q & 900 s Q & $\Delta$Q & 95\% interval & $\Delta$S & S up \\\midrule
10 & 3.6127 & 3.5481 & $-0.0646$ & $[-0.0987, -0.0306]$ & $+0.0023$ & 7 \\
25 & 3.5354 & 3.4253 & $-0.1101$ & $[-0.1615, -0.0617]$ & $+0.0122$ & 7 \\
40 & 3.5113 & 3.3187 & $-0.1927$ & $[-0.2566, -0.1403]$ & $+0.0178$ & 8 \\
\bottomrule\end{tabular}
\end{supptab}

At U40, $Q$ fell for all 16 singers when support increased to 900 seconds. The mean BYOL change was $+0.0178$ $[0.0070, 0.0300]$ despite an even split between 8 gains and 8 losses. Both runs took the same number of updates, but differed in which excerpts they used and how often they repeated them.

\clearpage
\section{Pitch and transposition controls}\label{b-pitch}
Each target converted P1 (female source) and P2 (male source). We grouped performances by whether the source and target shared a recorded sex label. Each target block contributed eight singers, and each source appears in both columns.
\begin{supptab}\centering
\caption{D16 changes under the original zero-shift recipe. S and D denote same and different source labels. The third column per metric is D minus S. Results average the three original seeds within each target.}
\label{tab:d16-label}
\small\setlength{\tabcolsep}{4pt}
\begin{tabular}{@{}lrrrrrr@{}}\toprule
Contrast & Q, S & Q, D & $\Delta$Q & BYOL, S & BYOL, D & $\Delta$BYOL \\\midrule
30 s, E20 vs E1 & $-0.1528$ & $-0.2280$ & $-0.0752$ & $+0.0456$ & $+0.0391$ & $-0.0065$ \\
900 s vs 30 s, E20 & $-0.1856$ & $-0.1334$ & $+0.0522$ & $-0.0010$ & $-0.0022$ & $-0.0012$ \\
900 s, E20 vs E3 & $+0.0938$ & $+0.0709$ & $-0.0229$ & $-0.0124$ & $-0.0144$ & $-0.0020$ \\
\bottomrule\end{tabular}
\end{supptab}

At 30 seconds, $Q$ declined more from E1 to E20 on different-label inputs. At E20, the loss from extending support to 900 seconds was larger on same-label inputs. Both declines were present within the same-label group. With only two performances, the melody and register also change with the source singer.

\paragraph{Holding the source fixed.}
For each of the 16 targets we repeated the different-label performance with a fixed octave change. We lowered P1 for male targets and raised P2 for female targets. This paired perturbation used the first training seed throughout. Its zero-shift control is the same seed, so the table below has a different averaging rule from Table~\ref{tab:d16-label}. 
\begin{supptab}\centering
\caption{Within-song dose or epoch contrasts at two pitch settings. Change is the octave-shifted contrast minus the original one. Intervals resample targets within the two blocks for the quality change.}
\label{tab:octave}
\small\setlength{\tabcolsep}{4pt}
\begin{tabular}{@{}lrrrrr@{}}\toprule
Contrast & Q, zero & Q, octave & Change & 95\% interval & BYOL change \\\midrule
30 s, E20 vs E1 & $-0.2131$ & $-0.1468$ & $+0.0663$ & $[-0.0132, 0.1408]$ & $-0.0226$ \\
900 s vs 30 s, E20 & $-0.1283$ & $-0.1472$ & $-0.0189$ & $[-0.1119, 0.0795]$ & $+0.0098$ \\
900 s, E20 vs E3 & $+0.0914$ & $-0.0049$ & $-0.0964$ & $[-0.1990, 0.0031]$ & $+0.0277$ \\
\bottomrule\end{tabular}
\end{supptab}

On the octave-shifted performance the 900 s minus 30 s contrast at E20 was $-0.1472$ SingMOS, a change of $-0.0189$ $[-0.1119, 0.0795]$ from the same-seed zero-shift contrast.

\paragraph{High-frequency diagnostic.}
In the D-series raw 48 kHz files we compared spectral energy at 8--24 kHz with energy at 0.2--8 kHz. We measured 4,612 distinct files spanning 4,640 external contexts, including the four E0 outputs. At 30 seconds the mean ratio rose by 0.77 dB from E1 to E20 while SingMOS declined. At 900 seconds it fell by 0.46 dB from E3 to E20 while SingMOS rose. The upper band lies outside the quality predictor's input bandwidth.

\clearpage
\section{Learning rate in the first 100 updates}\label{b-warmup}
We repeated each singer's 900-second run with one change to the learning-rate schedule. On successful update $u$, starting at one, we multiplied both networks' rates by $\min(u/100,1)$. The rates matched the controls after the first 99 updates. We reused the archived file lists, waveform features, F0 tracks and first training seed, and verified the donor tensors and minibatch sampler. Each curve covers 16 trajectories evaluated at six epochs on the two original songs. We prespecified E3 and E20 as the focal comparisons.
\begin{supptab}\centering
\caption{Learning-rate warmup minus the standard schedule. Q denotes SingMOS and S denotes BYOL. Differences are paired by target and source. Intervals condition on the first seed.}
\label{tab:warmup}
\small\setlength{\tabcolsep}{4pt}
\begin{tabular}{@{}rrrrrrr@{}}\toprule
Epoch & Original Q & Warmup Q & $\Delta$Q & 95\% interval & Q up & $\Delta$S \\\midrule
1 & 3.3024 & 3.6077 & $+0.3053$ & $[0.2315, 0.3759]$ & 15 & $-0.0254$ \\
3 & 3.2573 & 3.2613 & $+0.0039$ & $[-0.0856, 0.0956]$ & 8 & $-0.0042$ \\
5 & 3.2750 & 3.2912 & $+0.0162$ & $[-0.0524, 0.0827]$ & 9 & $-0.0046$ \\
10 & 3.3030 & 3.3496 & $+0.0466$ & $[-0.0250, 0.1143]$ & 11 & $-0.0143$ \\
15 & 3.2997 & 3.3508 & $+0.0511$ & $[-0.0137, 0.1123]$ & 10 & $+0.0051$ \\
20 & 3.3675 & 3.3325 & $-0.0351$ & $[-0.1102, 0.0400]$ & 7 & $+0.0020$ \\
\bottomrule\end{tabular}
\end{supptab}
\begin{suppfig}\centering
\includegraphics[width=.99\linewidth]{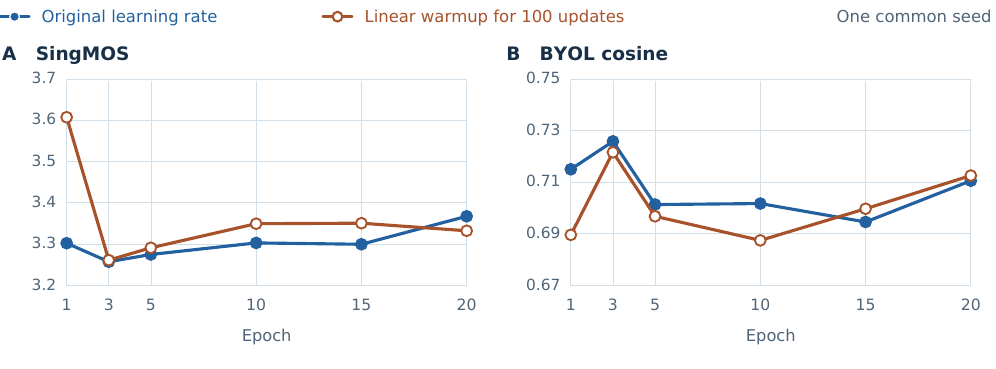}
\caption{The first checkpoint favors the slower start on predicted quality. Later differences fluctuate. The intervention affects both networks and each target supplies one training seed per arm.}
\label{fig:ramp}
\end{suppfig}

Relative to the same unadapted donor, $Q$ changed by $-0.4667$ under the original schedule and $-0.4628$ under warmup at E3. At E20 the corresponding changes were $-0.3565$ and $-0.3916$.

The largest gain from warmup came at E1, an exploratory checkpoint where higher $Q$ coincided with lower BYOL. By E3, the ramp had ended for every singer and the mean difference in $Q$ was close to zero. At E20 it favored the original schedule (Table~\ref{tab:warmup}). Both arms reset the AdamW moments. This single-seed comparison varies the early learning rates and their cumulative sum together and leaves the effect of optimizer history unresolved.

\clearpage
\section{Donor groups at a fixed update count}\label{sec:bridge}
The two groups in Table~\ref{tab:steps} differed in target similarity before adaptation. We examined the duration contrast within each group, then repeated it with alternative starting weights.

\begin{supptab}\centering\small
\caption{Exploratory breakdown at 40 updates on D16. Changes compare
900 with 30 seconds for the same target, seed and input. $Q$ is
SingMOS-Pro, $S$ is BYOL cosine, and $S_0$ is the unadapted donor's
mean cosine to the target references. Up counts singers with a strict gain.
The upper panel averages three seeds and both inputs per target. The
lower panel averages three seeds per target for each input.}
\label{tab:d16blockaudit}
\begin{tabular}{@{}lrrrrr@{}}
\toprule
Donor & Targets & $S_0$ & $\Delta Q$ & $\Delta S$ & $S$ up \\
\midrule
F012 & 8 & $0.7640$ & $-0.2493$ & $-0.0238$ & 0 \\
M001 & 8 & $0.4479$ & $-0.1360$ & $+0.0595$ & 8 \\
\midrule
Donor & Input & $\Delta Q$ & $\Delta S$ & $Q$ up & $S$ up \\
\midrule
F012 & P1 & $-0.2460$ & $-0.0198$ & 1 & 1 \\
F012 & P2 & $-0.2525$ & $-0.0278$ & 0 & 0 \\
M001 & P1 & $-0.1559$ & $+0.0556$ & 0 & 8 \\
M001 & P2 & $-0.1162$ & $+0.0634$ & 3 & 8 \\
\bottomrule
\end{tabular}
\end{supptab}

For the original donor, $Q$ fell for all 16 singers and for 75 of 96 recording--seed pairs. Exchanging the two donors separates the recipient group from its original starting voice.

\paragraph{Three additional starts.}
We changed the following factors one at a time while keeping the recipient recordings, segment selections, learning-rate clock and query pair fixed.
\begin{itemize}
\setlength{\itemsep}{1pt}
\item \textbf{Exchange.} We assigned M001 to D01--D08 and F012 to D09--D16, retaining E200. Each of the 16 singers now has both original donors.
\item \textbf{Within block.} We replaced F012 with F018 and M001 with M012. We excluded the original donors and members of the two short-support cohorts from the twelve eligible bank identities, then chose the higher E200 calibration score among the two remaining candidates in each block.
\item \textbf{Later epoch.} For the same two original donors, we transferred F012 at E250 and M001 at E350. Each of these epochs came from that donor's own development panel.
\end{itemize}

For each alternative start, 16 targets, two durations and three seeds gave 96 training runs. The 288 new runs yielded 864 checkpoint instances at U10, U25 and U40. We converted P1 and P2 at each checkpoint for 1,728 new outputs. All comparisons to the original start reuse its 576 outputs.

\subsection{Duration at matched update counts}
For outcome $Y$ and starting policy $a$ define
\[
 L_{ta}(u)=\overline{Y}_{ta,900}(u)-\overline{Y}_{ta,30}(u).
\]
The bars average the same two performances and three seeds. We compare $L_{ta}$ within target and report the change from the original policy $L_{ta}-L_{t0}$. Each interval uses 20,000 target resamples within the two original recipient blocks. Checkpoints share trajectories. Section~\ref{app:timed} gives the paired changes at each budget.

\paragraph{Predicted quality at U40.}
Mean SingMOS fell by 0.1659 to 0.2220 points with longer support. The loss affected all 16 targets under the original, exchanged and later starts and 14 under the within-block replacement. Relative to the original drop of $0.1927$ points, the later start changed the duration contrast by $-0.0293$ $[-0.1037,0.0457]$.

\paragraph{Target similarity at U40.}
When M001 replaced F012 for D01--D08, the BYOL difference between 900 and 30 seconds changed from $-0.0238$ to $+0.0413$. The reverse exchange for D09--D16 reduced the difference from $+0.0595$ to $+0.0104$. Across the four policies on these same 16 singers, the mean gain ranged from $0.0101$ to $0.0258$, with eight to twelve singers gaining per policy.

\clearpage
\section{Matched comparisons across four starts}\label{app:timed}
We paired seeds and songs within each of the 16 recipients before averaging. Table~\ref{tab:altbudget} varies the starting weights at fixed duration. At U40, the first panel of Table~\ref{tab:dir} varies duration within each start. Its lower panels return to the original start as the comparator at each duration.

\begin{supptab}\centering\small
\caption{Alternative minus original initialization. Q and S denote SingMOS and BYOL. The three pairs of columns come from successive points on the same trajectories.}
\label{tab:altbudget}
\setlength{\tabcolsep}{4pt}
\begin{tabular}{@{}lrrrrrrr@{}}\toprule
 && \multicolumn{2}{c}{U10}&\multicolumn{2}{c}{U25}&\multicolumn{2}{c}{U40}\\
\cmidrule(lr){3-4}\cmidrule(lr){5-6}\cmidrule(lr){7-8}
Start & s & $\Delta Q$ & $\Delta S$ & $\Delta Q$ & $\Delta S$ & $\Delta Q$ & $\Delta S$\\\midrule
Exchange & 30 & $+0.0247$ & $+0.0118$ & $-0.0221$ & $-0.0012$ & $-0.0108$ & $+0.0008$ \\
Exchange & 900 & $-0.0234$ & $+0.0152$ & $-0.0243$ & $+0.0099$ & $+0.0050$ & $+0.0087$ \\
Within block & 30 & $-0.1793$ & $+0.0304$ & $-0.1952$ & $+0.0296$ & $-0.1979$ & $+0.0241$ \\
Within block & 900 & $-0.1955$ & $+0.0131$ & $-0.2186$ & $+0.0239$ & $-0.1712$ & $+0.0163$ \\
Later epoch & 30 & $+0.0135$ & $+0.0006$ & $+0.0330$ & $+0.0044$ & $+0.0302$ & $-0.0045$ \\
Later epoch & 900 & $+0.0012$ & $-0.0138$ & $+0.0094$ & $-0.0019$ & $+0.0009$ & $-0.0006$ \\
\bottomrule\end{tabular}\end{supptab}
\begin{supptab}\centering\small
\caption{Predicted quality at U40. Intervals use target resampling within the two recipient blocks. Opposite counts singers for whom the two changes differed in sign. $P$ is the SQUIM PESQ prediction.}
\label{tab:dir}
\setlength{\tabcolsep}{3.6pt}
\begin{tabular}{@{}lrrrrr@{}}\toprule
Start & $\Delta Q$ & 95\% interval & $\Delta P$ & 95\% interval & Opposite\\\midrule
\multicolumn{6}{@{}l}{\emph{900 s minus 30 s within start}}\\
Original & $-0.1927$ & $[-0.2566,-0.1403]$ & $-0.1559$ & $[-0.2212,-0.0970]$ & 2 \\
Exchange & $-0.1768$ & $[-0.2183,-0.1341]$ & $-0.0637$ & $[-0.1494,0.0211]$ & 5 \\
Within block & $-0.1659$ & $[-0.2128,-0.1179]$ & $-0.1890$ & $[-0.2483,-0.1309]$ & 4 \\
Later epoch & $-0.2220$ & $[-0.2758,-0.1660]$ & $-0.1079$ & $[-0.1773,-0.0339]$ & 5 \\
\midrule
\multicolumn{6}{@{}l}{\emph{Alternative minus original at 30 s}}\\
Exchange & $-0.0108$ & $[-0.0744,0.0482]$ & $-0.0304$ & $[-0.0922,0.0275]$ & 8 \\
Within block & $-0.1979$ & $[-0.2485,-0.1494]$ & $+0.0821$ & $[0.0106,0.1452]$ & 8 \\
Later epoch & $+0.0302$ & $[-0.0159,0.0795]$ & $+0.0212$ & $[-0.0355,0.0756]$ & 6 \\
\midrule
\multicolumn{6}{@{}l}{\emph{Alternative minus original at 900 s}}\\
Exchange & $+0.0050$ & $[-0.0380,0.0472]$ & $+0.0618$ & $[-0.0291,0.1535]$ & 7 \\
Within block & $-0.1712$ & $[-0.2351,-0.1064]$ & $+0.0491$ & $[-0.0203,0.1222]$ & 7 \\
Later epoch & $+0.0009$ & $[-0.0385,0.0406]$ & $+0.0693$ & $[0.0223,0.1234]$ & 8 \\
\bottomrule\end{tabular}\end{supptab}

For the within-block replacement, the mean change in predicted PESQ was positive at both durations, with the interval spanning zero only at 900 seconds. Increasing duration within any one starting policy lowered both mean quality scores.

\paragraph{Time at matched updates.}
The 288 new trajectories used 11,520 paired updates in 5.85 summed L4 training hours. Saving occupied 57.9\% of that time. We wrote full training states at the end of 129 of the 144 short-material runs and none of the long ones. Median times for the short and long runs were 114.63 and 39.19 s including saves, and 27.25 and 33.43 s excluding them. All times exclude preparation, conversion, scoring and queueing.

\clearpage
\section{Identity checks with a second reference}\label{sec:donorconflict}
The four starts yielded 768 outputs at U40. Two contrasts in Table~\ref{tab:dir} share the same condition, the within-block replacement adapted on 30 seconds.

\paragraph{Changing the donor at 30 seconds.}
Replacing the donor lowered mean $Q$ and raised mean $P$ on each of P1 and P2. Averaging over both songs, eight singers showed that pattern, two gained on both measures and six lost on both.

\paragraph{Extending support with the replacement donor.}
When we kept that donor and increased support to 900 seconds, both predictors gave lower scores for twelve singers.

\subsection{Checking identity against another work}
\label{sec:dualref}
For 14 singers, R2 came from the native training pool even though it was disjoint from the adaptation set. To check sensitivity to that overlap, we used the 20-second self-query R1, a work held out of native training, only as a reference for P1 and P2. We computed ECAPA cosine $I$ on four-second windows with RMS at least 0.001 and duration at least one second, requiring two eligible windows covering at least half the recording. The strict rule required every window to pass. We reused 88 valid strict R2 scores on the original 192 outputs.

\begin{suppfig}\centering
\includegraphics[width=0.89\linewidth]{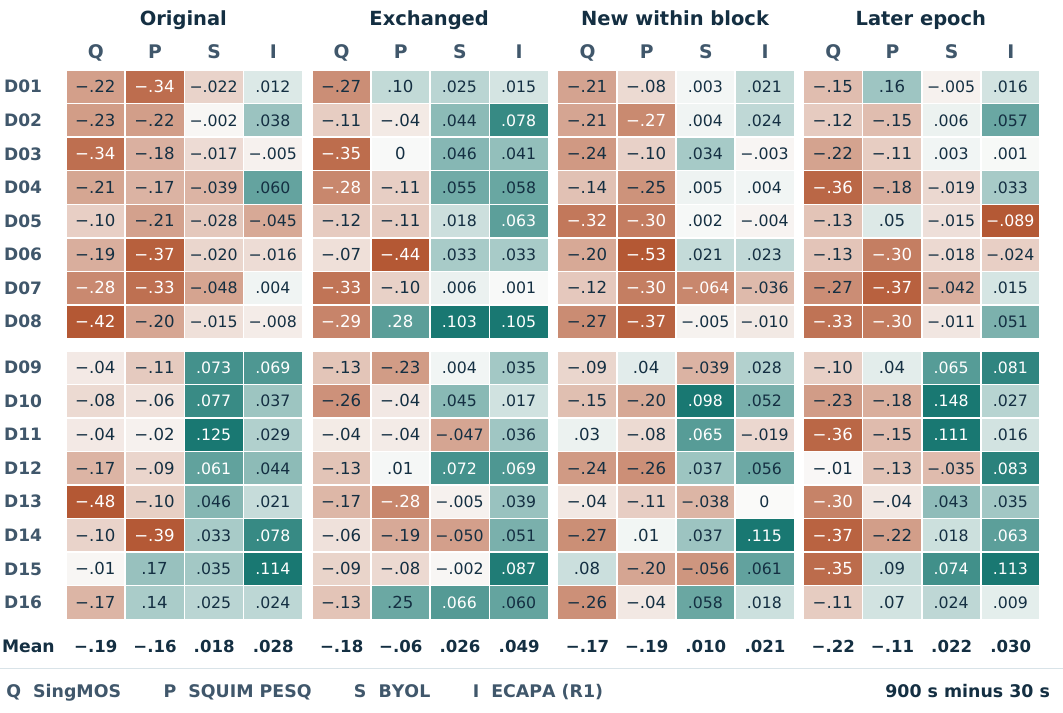}
\caption{All target means at U40 for 900 s minus 30 s. $P$ is estimated PESQ and $I$ uses R1. Green indicates an increase and rust a decrease. Color saturates at $0.40$, $0.39$, $0.09$ and $0.09$ in absolute value for $Q,P,S,I$, respectively. Values are rounded for display.}
\label{fig:donors-target}
\end{suppfig}

For the original start, the mean increase in ECAPA at U40 was $+0.0284$ on R1 and $+0.0249$ on R2. Two singers changed direction with the reference. D12 failed the strict rule on R1 and D15 on R2, leaving 14 singers with strict mean changes of $+0.0213$ and $+0.0187$. The mean R1 gain ranged from $+0.0206$ to $+0.0493$ across starting policies and stayed positive for each after omitting D12.

\clearpage
\section{Central windows and paired edits}\label{sec:withinwave}
For the two U40 contrasts in Section~\ref{sec:donorconflict} we paired outputs within recipient, performance and training seed. The 16 recipients, two performances and three seeds yielded 96 pairs per contrast. The two comparisons share the 30-second replacement condition, giving 288 distinct outputs.

We resampled each output to 16-kHz mono by polyphase filtering and gave both predictors the same samples. We compared the central ten seconds (15--25) with three adjacent ten-second windows spanning seconds 5--35. We also split the central window into four, four and two seconds and weighted scores by duration. We retained the original full-file scores for both contrasts.

\begin{supptab}\centering\small
\caption{Two decisions on the same recipients. Replacement means the new donor minus the original donor. Duration means 900 minus 30 seconds using the replacement. Columns report the difference of target means.}
\label{tab:wave16}
\setlength{\tabcolsep}{6pt}
\begin{tabular}{@{}lrrrr@{}}\toprule
&\multicolumn{2}{c}{Replacement}&\multicolumn{2}{c}{Duration}\\
\cmidrule(lr){2-3}\cmidrule(l){4-5}
Input to the two predictors & $\Delta Q$ & $\Delta P$ & $\Delta Q$ & $\Delta P$\\\midrule
Original procedures & $-0.1979$ & $+0.0821$ & $-0.1659$ & $-0.1890$ \\
Three adjacent 10 s windows & $-0.2101$ & $+0.1318$ & $-0.1605$ & $-0.1714$ \\
Central 10 s & $-0.1334$ & $+0.1858$ & $-0.2036$ & $-0.2970$ \\
Central 4, 4, 2 s & $-0.1303$ & $+0.1286$ & $-0.2398$ & $-0.2398$ \\
TorchAudio resampling & $-0.1337$ & $+0.1887$ & $-0.1956$ & $-0.3000$ \\
Common K-weighted level & $-0.1334$ & $+0.1858$ & $-0.2036$ & $-0.2970$ \\
\bottomrule\end{tabular}
\end{supptab}

\paragraph{Direction and magnitude.}
The sign pattern held under all six procedures in Table~\ref{tab:wave16}. On identical central windows, replacement gave $\Delta Q=-0.1334$ $[-0.2260,-0.0549]$ and $\Delta P=+0.1858$ $[0.0738,0.2886]$. Expanding support with the replacement fixed gave $-0.2036$ $[-0.2858,-0.1255]$ and $-0.2970$ $[-0.4129,-0.1939]$, respectively.

Splitting the ten seconds reduced the replacement advantage on $P$ by $0.0572$ $[0.0351,0.0789]$. Switching the resampler to TorchAudio changed each difference by less than 0.004. Matching gated K-weighted levels at $-23$ left the signs unchanged. SQUIM divides each input by 20 times its RMS before encoding \cite{squimforward}, which limits sensitivity to overall gain.

\paragraph{Intervals.}
The signal diagnostics use 10,000 paired target draws within blocks, keeping both input recordings fixed.

\subsection{Separating spectral shape and local amplitude}
\label{sec:envelope}
We adjusted the two recordings in each pair symmetrically, moving their long-term spectra or short-time amplitude envelopes toward each other and then away. We also matched envelopes after correcting spectra. For each predictor we measured the edited score gap minus the initial gap on the same ten seconds. All 192 pairs retain their timing and original file-specific RMS. Section~\ref{app:audio16} gives the transformations and content checks.

In the replacement comparison, envelope matching reduced the envelope separation from 2.02 to 0.63 dB. It moved $\Delta Q$ toward zero by 0.0569 $[0.0340,0.0787]$ and $\Delta P$ toward zero by 0.0610 $[0.0343,0.0862]$. Increasing the separation moved them in the opposite directions. Spectral matching alone changed the two gaps by $+0.0087$ and $-0.0038$, both with intervals crossing zero.

For the duration comparison, matching envelopes moved the gaps in opposite directions while leaving both negative. Matching both features retained gaps of $-0.2376$ in $Q$ and $-0.2642$ in $P$. The shorter support retained its lead on both measures under all five edits.

\clearpage
\section{Waveform and content checks}\label{app:audio16}
The companion study also uses these 288 central ten-second excerpts in its sensitivity analysis.

\paragraph{Manipulations.}
We estimated log levels relative to total power in 18 fixed bands using Welch spectra (1,024-sample Hann windows, 512-sample hop, 2,048-point transform). Band edges in Hz were 0, 125, 200, 300, 425, 600, 800, 1000, 1300, 1600, 2000, 2450, 2950, 3500, 4200, 5000, 5900, 6900 and 8000. A centered 513-tap filter moved each side by half the between-file difference in each band, capped at 6 dB. For envelope matching we used 80-ms RMS windows at a 20-ms hop relative to the file RMS, a $-50$ dB floor and a 9 dB cap per side. We interpolated corrections between window centers. Reversing the sign of each correction increased separation. The joint condition applied the spectral edit first.

\begin{supptab}\centering\small
\caption{Predictor response on 288 distinct converted files. Counts require two successive decreases from baseline to mild to strong. The last two columns are the mean change from baseline under the stronger intervention, in the original units.}
\label{tab:corruption16}
\setlength{\tabcolsep}{5pt}
\begin{tabular}{@{}lrrrr@{}}\toprule
Increasing severity & $Q$ count & $P$ count & $Q$ change & $P$ change\\\midrule
Noise, 30 to 15 dB SNR & 215 & 261 & $-0.8882$ & $-0.5182$ \\
Clipping, 0.5\% to 5\% & 81 & 223 & $-0.0057$ & $-0.0943$ \\
Low-pass, 6 to 3 kHz & 6 & 201 & $+0.3423$ & $-0.3039$ \\
\bottomrule\end{tabular}
\end{supptab}

We shared the Gaussian noise realization within each input, clipped at absolute-amplitude percentiles and applied a sixth-order Butterworth low-pass in both directions. Each edit restored the original RMS.

\paragraph{Prediction on the other input.}
We fit a ridge regression on one performance and evaluated it on the other, then reversed their roles. The model used 17 standardized acoustic differences for 16 targets, mean squared loss and a penalty of 0.1. The training mean predicted both contrasts more accurately. Held-out $R^2$ was $-0.651$ on $Q$ and $-1.442$ on $P$ for replacement, and $-2.237$ and $-0.711$ for duration.

\subsection{The reliability of lyric and pitch checks}
\label{app:decode16}
For one repeat of D12, E20 meant 60 updates. Pitch verification used the saved U40 conversions on both queries.

VPA50 rose by 0.15 percentage points $[-0.1,0.4]$ on replacement and by 0.69 points $[0.5,0.9]$ when expanding support under the replacement. The latter improvement coexisted with lower values of both quality predictions.

\paragraph{Transcript coverage.}
We decoded seconds 5--35 in English with Whisper-small \cite{radford2023whisper} and greedy search, then normalized token edit distance by the longer sequence length. Of 144 outputs per recording, 89 on P1 and 12 on P2 yielded fewer than four tokens, while four on P1 and 27 on P2 reached the 128-token limit.

\begin{supptab}\centering\small
\caption{Sensitivity to the recognition filter. All changes use the original full-file predictors. Units count paired recordings and seeds before averaging. The initial 96 units per contrast come from 16 targets. Positive edit-distance changes mean greater disagreement with machine-decoded source tokens.}
\label{tab:edit16}
\setlength{\tabcolsep}{4.35pt}
\begin{tabular}{@{}llrrrrr@{}}\toprule
Contrast & Filter & Units & Targets & $\Delta Q$ & $\Delta P$ & Edit change\\\midrule
Donor & All & 96 & 16 & $-0.1979$ & $+0.0821$ & $-0.0352$ \\
Donor & Below cap & 80 & 16 & $-0.1836$ & $+0.0642$ & $-0.0371$ \\
Donor & 4 to 127 tokens & 36 & 15 & $-0.2072$ & $+0.0237$ & $-0.0168$ \\
\midrule
Duration & All & 96 & 16 & $-0.1659$ & $-0.1890$ & $+0.0972$ \\
Duration & Below cap & 74 & 16 & $-0.1503$ & $-0.1813$ & $+0.0972$ \\
Duration & 4 to 127 tokens & 32 & 14 & $-0.1113$ & $-0.1868$ & $+0.0359$ \\
\bottomrule\end{tabular}
\end{supptab}

Excluding capped decodes and sequences shorter than four tokens reduced the estimated duration effect on edit distance from $+0.0972$ to $+0.0359$ $[-0.012,0.088]$. This post hoc restriction changed the mix of singers in the transcript check alone. The primary analysis retained every conversion.

\clearpage
\section{Stability of paired score differences}\label{app:joint}
We kept both scores paired in each of 20,000 draws. For the bank, we independently resampled targets within blocks and the 17 source performers, retaining all eligible recordings from each sampled performer. For the duration experiment, we resampled eight targets per block with both queries fixed. The PCG64 seeds were 831202 and 831203, respectively. All choices stayed fixed.

\begin{supptab}\centering\small
\caption{Sign of SingMOS followed by sign of predicted PESQ. The left counts recipients. The right counts resampled means. Equals denotes a tie on at least one measure. No resampled mean was tied. C, W and T have 110 probes. Stars mark the similarity constraint. All duration and starting-weight comparisons use U40.}
\label{tab:joint}
\setlength{\tabcolsep}{3.6pt}
\begin{tabular}{@{}lrrrrrrrrr@{}}\toprule
& \multicolumn{5}{c}{Individual targets} & \multicolumn{4}{c}{Mean over resampled targets}\\
\cmidrule(lr){2-6}\cmidrule(lr){7-10}
Contrast & $++$ & $+-$ & $-+$ & $--$ & $=$ & $++$ & $+-$ & $-+$ & $--$\\\midrule
\multicolumn{10}{@{}l}{\emph{Checkpoint choice, 96 singers}}\\
C minus E200 & 47 & 21 & 12 & 7 & 9 & 20,000 & 0 & 0 & 0 \\
W minus E200 & 54 & 17 & 14 & 8 & 3 & 20,000 & 0 & 0 & 0 \\
T minus E200 & 52 & 24 & 10 & 6 & 4 & 20,000 & 0 & 0 & 0 \\
T* minus E200 & 42 & 18 & 9 & 5 & 22 & 20,000 & 0 & 0 & 0 \\
T minus W & 17 & 18 & 6 & 9 & 46 & 6,161 & 13,771 & 10 & 58 \\
T minus C & 24 & 18 & 7 & 14 & 33 & 7,083 & 12,848 & 6 & 63 \\
W minus C & 24 & 15 & 13 & 23 & 21 & 7,551 & 5,027 & 2,792 & 4,630 \\
T* minus W* & 11 & 13 & 7 & 18 & 47 & 1,233 & 7,937 & 977 & 9,853 \\
T* minus C* & 21 & 23 & 5 & 11 & 36 & 5,334 & 14,654 & 3 & 9 \\
\midrule
\multicolumn{10}{@{}l}{\emph{900 s minus 30 s within each start, 16 singers}}\\
Original & 0 & 0 & 2 & 14 & 0 & 0 & 0 & 0 & 20,000 \\
Exchange & 0 & 0 & 5 & 11 & 0 & 0 & 0 & 1,489 & 18,511 \\
Within block & 0 & 2 & 2 & 12 & 0 & 0 & 0 & 0 & 20,000 \\
Later epoch & 0 & 0 & 5 & 11 & 0 & 0 & 0 & 42 & 19,958 \\
\midrule
\multicolumn{10}{@{}l}{\emph{Within-block replacement minus original start, 16 singers}}\\
Within, 30 s & 2 & 0 & 8 & 6 & 0 & 0 & 0 & 19,757 & 243 \\
Within, 900 s & 3 & 0 & 7 & 6 & 0 & 0 & 0 & 18,327 & 1,673 \\
\bottomrule\end{tabular}\end{supptab}

T improved both scores over E200 in every resample. Against W, the most frequent outcome was a gain on $Q$ alone. At 30 seconds, within-block replacement lowered mean $Q$ and raised mean $P$ in 19,757 draws.

\end{document}